\documentclass[pdflatex,sn-mathphys-num, twocolumn]{sn-jnl}

\usepackage{graphicx}%
\usepackage{multirow}%
\usepackage{amsmath,amssymb,amsfonts}%
\usepackage{amsthm}%
\usepackage{mathrsfs}%
\usepackage[title]{appendix}%
\usepackage{xcolor}%
\usepackage{textcomp}%
\usepackage{manyfoot}%
\usepackage{booktabs}%
\usepackage{algorithm}%
\usepackage{algorithmicx}%
\usepackage{algpseudocode}%
\usepackage{listings}%
\usepackage{tabularx}
\newcolumntype{L}{>{\raggedright\arraybackslash}X}

\theoremstyle{thmstyleone}%

\theoremstyle{thmstyletwo}%

\theoremstyle{thmstylethree}%

\begin{document}

\title[Article Title]{Self-organized soliton crystals in exceptional-point semiconductor lasers}

\author[1]{\fnm{Artem} \sur{Prokoshin}}

\author[1]{\fnm{Saud} \sur{Alabdulal}}

\author[1]{\fnm{Xiangpeng} \sur{Ou}}

\author[1]{\fnm{Mikhail} \sur{Mishevskii}}

\author[1]{\fnm{Nikita} \sur{Kondratiev}}

\author[1]{\fnm{Aram} \sur{Mkrtchyan}}

\author*[1]{\fnm{Yating} \sur{Wan}}\email{yating.wan@kaust.edu.sa}

\affil[1]{\orgdiv{Integrated Photonics Lab, CEMSE}, \orgname{King Abdullah University of Science and Technology (KAUST)}, \orgaddress{\city{Thuwal}, \postcode{23955}, \state{Makkah Province}, \country{Saudi Arabia}}}

\abstract{Bright optical solitons generally require anomalous dispersion \cite{kippenberg2011microresonator}, while soliton crystals additionally require a mechanism that selects their pulse spacing \cite{cole2017soliton}. A semiconductor laser provides neither by itself. Here, we show that evanescently coupling two electrically pumped quantum-dot lasers supplies both from the laser dynamics alone. Mode hybridization creates anomalous dispersion windows \cite{yuan2023soliton}, enabling soliton generation via mode-locking without a saturable absorber. The same coupling creates an exceptional point (EP) \cite{miri2019exceptional}. Near it, a parametric-gain instability of the single-mode state drives self-organization into a soliton crystal. The pulse spacing is selected dynamically by the parametric-gain maximum at a finite mode number, rather than by a fixed spectral feature or cavity geometry. Across coupled Fabry-P\'erot and ring lasers, we observe dark fundamental solitons and soliton crystals up to sixth order with comb spacings of 24-428 GHz. The comb repetition rate and central wavelength are electrically reconfigurable, and the combs serve as a multi-wavelength source for optical communication at 32 Gbit s$^{-1}$ per channel.}

\maketitle

Optical frequency combs based on temporal solitons are central to optical communications \cite{marin2017microresonator, jorgensen2022petabit, corcoran2025optical}, ranging \cite{suh2018soliton, riemensberger2020massively}, sensing \cite{li2024coherently}, spectroscopy \cite{suh2016microresonator, picque2019frequency}, and microwave generation \cite{yi2015soliton, spencer2018optical, liu2020photonic, diddams2020optical}. On chips they have been developed primarily in passive Kerr microresonators driven by an external pump laser, where low-loss waveguides and dispersion engineering enable stable broadband operation \cite{liu2021high}. For photonic integrated circuits, the natural soliton source would be a laser itself, electrically pumped and compatible with active integration \cite{meng2022dissipative}. Yet, soliton and soliton crystal (SC) generation in semiconductor lasers remains much less mature than in passive microresonators. The reason is that a laser cavity rarely provides, by itself, the two things a SC needs: anomalous dispersion that supports solitons and a mechanism that sets the SC order $N$.

Bright solitons need anomalous group velocity dispersion (GVD) to balance nonlinearity and stabilize the circulating pulse, although combs can form in normal-GVD resonators as flat-top platicon pulses with much narrower optical spectra \cite{lobanov2015frequency, kondratiev2020numerical, jorgensen2022petabit}. In semiconductor lasers, where the native waveguide dispersion is typically normal, mode-locked pulse generation generally requires an additional mechanism such as a saturable absorber, while normal dispersion also limits the achievable comb bandwidth. In whispering gallery mode resonators, microring resonators, and optical fibres, anomalous dispersion is achieved by engineering the cavity cross-section \cite{yang2016broadband, liu2021high, ainslie1986review}. The same strategy is harder to apply to semiconductor lasers, where the waveguide cross-section is fixed by the epitaxial stack and the gain design \cite{meng2022dissipative, bidaux2018coupled}. The usual workaround, dispersion-compensating mirrors \cite{villares2016dispersion, bricout2025pulse, wildi2023dissipative, nardi2024integrated}, provides anomalous dispersion but adds fabrication complexity. 

\begin{figure*}[!htbp]
\centering
\includegraphics[width=0.99\textwidth]{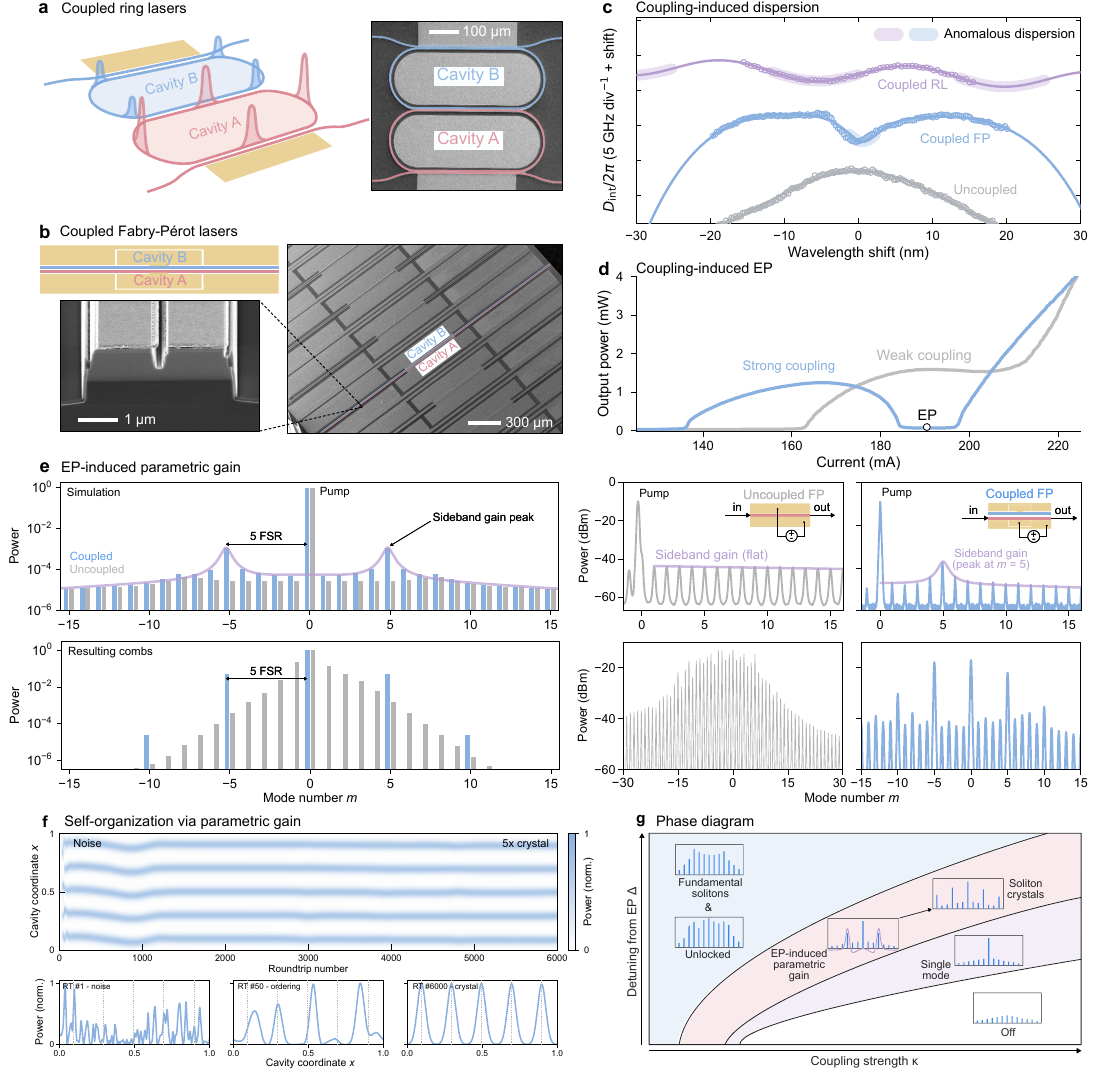}
\caption{\textbf{Coupled semiconductor lasers as a platform for soliton crystal generation.} \textbf{a}, Schematic and SEM of coupled racetrack-shaped ring lasers. \textbf{b} Schematic and top-view SEM image of coupled Fabry-P\'erot lasers, and SEM image of the coupling region. Both RL and FP configurations feature independent electrical contacts for cavities A and B, allowing for independent electrical control of both cavities. \textbf{c}, Measured (dots) and fitted (solid lines) integrated dispersion ($D_{\mathrm{int}}$) curves of an uncoupled FP laser (grey), coupled FP lasers (blue) and coupled ring lasers (purple). Dispersion of the uncoupled device is always normal, coupled FP features one anomalous dispersion window, and coupled RL feature periodically occurring windows of anomalous dispersion. Curves are shifted for presentation clarity.  \textbf{d}, Representative L-I curves of the EP lasers. The blue curve corresponds to a device with strong coupling (coupling gap 500~nm), with the power going to zero at the EP. The grey curve corresponds to a device with weak coupling (coupling gap 900~nm), featuring a dip in power at the EP. Throughout this work, SCs are observed in the vicinity of the EP. \textbf{e} Simulated (top left) and experimentally measured (top right) single-mode instability near the EP of the coupled-laser system, and absence thereof in an uncoupled (single) laser. The laser is optically injected at an arbitrary longitudinal mode ($m=0$) within the gain spectrum, and the mode $m=5$ experiences anomalous amplification, indicating finite-mode-number parametric gain, while in the uncoupled case, the side-mode intensity profile is flat, indicating the absence of positive parametric gain. In both cases, the lasers are electrically pumped just below threshold (in the coupled case, only cavity A is pumped). The distance between the pump and the sideband gain peak, $N$ (in this example $N=5$), selects the order of the resulting SC in both simulations (bottom left) and experiments (bottom right). \textbf{f}, Simulated process of the self-organization of a fifth-order SC from noise. The intensity snapshots show the intensity distributions at different times; during the ordering process, the pulses are unevenly spaced across the cavity because there are no geometric features that enforce specific pulse positions. \textbf{g}, Qualitative phase diagram of the system. Coupling $\kappa$ represents the evanescent coupling strength between the cavities, and is fixed in each device. Detuning from the EP $\Delta$ is a system parameter which can be tuned by changing the injection current in the cavities, thus, one device can be tuned to operate in different regimes. Near the EP and with strong enough coupling, the device is off. At higher detuning, single-mode operation and SCs can be observed. The remainder of the parameter space features fundamental solitons as well as unlocked states where the device does not generate pulses. The diagram is symmetric for negative detuning, meaning that similar states are observed on both sides of the EP.  RT, roundtrip; FSR, free spectral range.}\label{fig1}
\end{figure*}

Dispersion alone, however, does not set the pulse spacing of an SC, a state of N solitons evenly spaced around the cavity \cite{cole2017soliton}. There are several mechanisms to impose $N$: colliding-pulse mode-locked lasers fix it through the cavity geometry, where saturable absorbers or artificial defects split the cavity into $N$ equal parts \cite{martins1994multiple, kazakov2021defect}. In such systems, very high repetition rates have been achieved \cite{arahira1994terahertz, shimizu1997860}, but at a cost of a raised lasing threshold and reduced output power; moreover, the repetition rate is fixed at fabrication. In Kerr SCs, $N$ is determined from the spectral distance between the pumped mode and a fixed spectral feature \cite{liu2014investigation} -- either an avoided mode crossing \cite{karpov2019dynamics} or a control laser \cite{lu2021synthesized}. Other schemes achieve harmonic mode-locking via an injected microwave drive \cite{heckelmann2023quantum, marzban2026quantum}. A few demonstrations come closer to self-organization, with $N$ emerging from the laser dynamics instead. Quantum cascade lasers can form combs with very high harmonic numbers \cite{kazakov2017self, piccardo2018harmonic, forrer2021self} through Rabi splitting of the gain spectrum, which requires extremely short carrier relaxation times, limiting this mechanism to fast-gain lasers \cite{mansuripur2016single, silvestri2026effective}.  Multi-pulse states also appear in fibre lasers through long-range pulse repulsion \cite{grudinin1997passive}. In neither of the above cases is the pulse number selected or switched by a controllable coupling-induced parametric instability. The open question is therefore whether a laser can generate both anomalous dispersion and pulse-number selection purely from its own dynamics.

Here, we show that inter-cavity coupling can provide both requirements for soliton-crystal generation. Hybridization of longitudinal modes produces effective anomalous-dispersion windows \cite{yuan2023soliton, ji2024multimodality, ji2025dispersive, ji2026multicolor}, while the non-Hermitian gain–loss configuration gives rise to an exceptional point (EP) \cite{liertzer2012pump, miri2019exceptional}. Near the EP, a finite-mode-number instability of the single-mode lasing state selectively amplifies sidebands at a preferred mode number, dynamically selecting the periodicity of the resulting soliton crystal. 

We demonstrate this mechanism in coupled quantum-dot ring lasers (Fig. \ref{fig1}a) and Fabry-P\'erot lasers (Fig. \ref{fig1}b), with independent electrical control of the two cavities. Measured dispersion profiles reveal coupling-induced anomalous-dispersion windows (Fig. \ref{fig1}c), while nonlinear light-current (L-I) characteristics identify the EP (Fig. \ref{fig1}d). Simulations and optical-injection experiments reveal selective sideband amplification at a finite mode number (Fig. \ref{fig1}e), and time-domain simulations demonstrate the self-organization of soliton crystals from noise (Fig. \ref{fig1}f). The corresponding operating regimes are summarized in a qualitative phase diagram (Fig. \ref{fig1}g). Experimentally, we observe fundamental dark solitons and higher-order soliton crystals, with comb spacings ranging from 24 to 428 GHz. We further demonstrate electrical switching of the crystal order, wavelength tuning over 25 nm, and wavelength-division-multiplexed optical communication at 32 Gbit s$^{-1}$ per channel, with bit-error rates below the hard-decision forward-error-correction threshold.

\section*{Coupling-induced anomalous dispersion}\label{sec2}

\begin{figure*}[!htbp]
\centering
\includegraphics[width=0.95\textwidth]{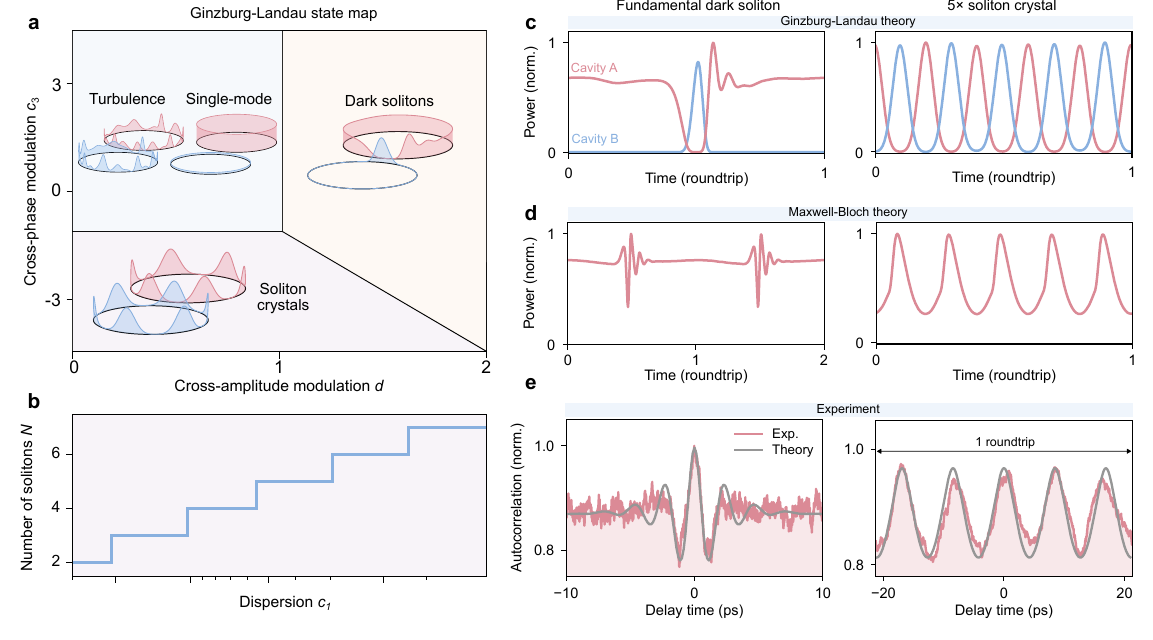}
\caption{\textbf{Fundamental solitons and soliton crystals in theory and experiment.} \textbf{a}, Phase diagram of the CCGLE in the Benjamin-Feir instability regime featuring three regions: top left containing single-mode and turbulent regimes, top right containing dark fundamental solitons, and bottom left containing SCs. \textbf{b}, Number of solitons $N$ as a function of the dispersion parameter $c_1$ calculated from the CCGLE in the SC regime. Here, $c_1$ is negative and increasing from left to right. \textbf{c}, Intensity profiles of two distinct states of the CCGLE - fundamental dark soliton (left) and a fifth-order SC (right). In the dark soliton, a dip in cavity A is followed by an aftershock, while the cavity B waveform is a single bright pulse. An SC is a state of several (in this example five) bright solitons equally spaced around the cavity, with peaks in cavity B corresponding to dips in cavity A. \textbf{d}, The same states as solutions of the coupled Maxwell-Bloch equations. \textbf{e}, The same states observed in experiments in the vicinity of the EP. Left, autocorrelation trace of a dark pulse observed from cavity A of a coupled FP device. Right, autocorrelation trace of a fifth-order SC obtained from cavity A of the same device (roundtrip time of the device is 42~ps). The theoretical autocorrelation traces are computed directly from the time traces obtained from the Maxwell-Bloch model that are shown in \textbf{d}.}\label{fig2}
\end{figure*}

We realize the coupled-laser system using O-band semiconductor quantum-dot lasers \cite{norman2018perspective, zhou2023prospects} in two configurations: coupled ring lasers (RL) and coupled Fabry–Pérot (FP) lasers (Fig. \ref{fig1}a,b). In both configurations, the cavities are connected by an evanescent coupling region and are independently electrically contacted, allowing separate control of their gain, loss and relative detuning.

Evanescently coupling two resonators splits their longitudinal modes into two families with frequencies $\omega_m^\pm$, each with its own dispersion profile. In both the FP and RL cases, the coupling-induced contributions to the two families have equal magnitude but opposite sign, producing effectively anomalous dispersion for one family, provided the coupling-induced contribution is larger than the inherent waveguide GVD. For coupled RL, the dispersion profile takes the form \cite{yuan2023soliton} (full expression in Supplementary Information):
\begin{equation}
    \omega_m^\pm = \omega_m \pm \frac{D_1}{2\pi} \textrm{arccos}\left( \textrm{cos}(\kappa L) \ \textrm{cos}\left( 2\pi m \frac{k_-}{k_+} \right) \right)
\end{equation}
where $m$ is the mode number, $\omega_m$ are the uncoupled mode frequencies, $D_1$ is the uncoupled free spectral range (FSR), $\kappa$ is the coupling strength per unit length, $L$ is the coupling length, and $k_\pm=(k_A\pm k_B)/2$, with $k_A$ and $k_B$ the propagation wavevectors in cavities A and B. The dispersion profile depends periodically on the mode number, producing recurring windows of anomalous dispersion (Fig. \ref{fig1}c), which, as shown later, enable wavelength-tunable solitons. For coupled FP, the dispersion profile is:
\begin{equation}
    \omega_m^\pm = \omega_m \pm \frac{D_1}{2\pi} \sqrt{(\kappa L)^2+\ \left(2\pi m\frac{k_-}{k_+}\right)^2}
\end{equation}
In this case, the profile is not periodic and has a single anomalous-dispersion window near $m=0$. The measured profiles in Fig. \ref{fig1}c show anomalous-dispersion windows in both coupled geometries, whereas a single FP cavity has normal GVD throughout.

\begin{figure*}[!htbp]
\centering
\includegraphics[width=0.99\textwidth]{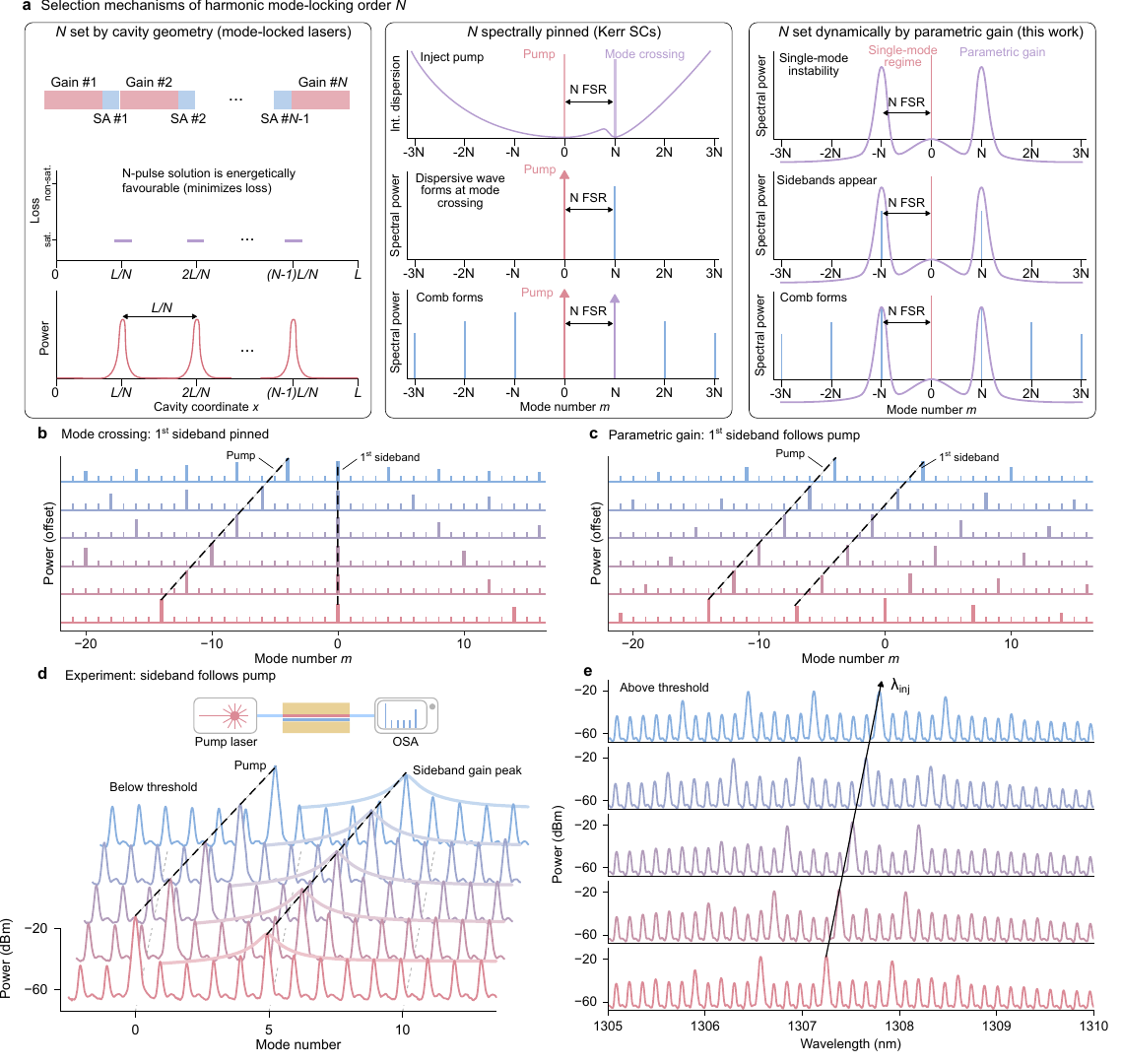}
\caption{\textbf{Mechanism of soliton crystal formation.} \textbf{a}, Comparison of three mechanisms of harmonic mode locking. Left, colliding-pulse mode-locking in semiconductor lasers, where operation at the $N$-th harmonic is enforced via the cavity geometry by splitting the laser cavity into $N$ equal parts by saturable absorbers (SA). Centre, avoided-mode-crossing-based and control-laser-based mechanism common in Kerr SCs. Operation at the $N$-th harmonic is enforced by spectral distance between the pumped mode and either the mode-crossing or the control laser. Right, parametric gain mechanism, in which the harmonic order $N$ is selected by the position of the parametric gain spectrum relative to the single-mode. \textbf{b}, Behavior of the mode crossing mechanism when changing the pump wavelength: the first sideband is pinned at a specific mode number, and the comb spacing changes when changing the pumped mode number. \textbf{c}, Behaviour of the parametric gain mechanism when changing the pump wavelength: the sideband translates together with the pumped mode, and always stays at a fixed number of modes away from it. \textbf{d}, Experimentally measured sideband gain profiles of the coupled-laser system operated just below threshold with changing pump wavelength. The sideband gain peak always stays 5 FSRs away from the pumped mode, indicating that there is no pinned mode. \textbf{e}, Grid-switching of above-threshold SC states by weak external optical injection at a wavelength indicated by $\lambda_{\textrm{inj}}$, further proving that there is no pinned mode, and therefore the mechanism is consistent with parametric gain. }\label{fig3}
\end{figure*}

\section*{Solitons near the EP}

Beyond modifying the cavity dispersion, the coupling also fundamentally changes the lasing dynamics. The balance between gain (cavity A), loss (cavity B) and coupling gives rise to an EP that can be accessed by changing the detuning between the cavities (experimentally by tuning the injection current, which adjusts the detuning via the linewidth enhancement factor \cite{henry1982theory} and the thermo-optic effect). The vicinity of the EP is identified through the characteristic nonlinear light-current (L-I) curve, with strongly coupled devices switching off near the EP \cite{liertzer2012pump, peng2014loss, brandstetter2014reversing, ji2023tracking}, and weakly coupled devices exhibiting a power drop (Fig. \ref{fig1}d). Because the coupling strength is fixed in each device, the detuning from the EP is the main experimental control parameter (Fig. \ref{fig1}g).

To classify the nonlinear states accessible in this system, we use the system of coupled complex Ginzburg-Landau equations (CCGLE), first studied by Sakaguchi \cite{sakaguchi1996localized}:
\begin{gather}
    \partial_tA=A+(1+ic_1)\partial_z^2A-(1+ic_2)|A|^2A+(d+ic_3)|B|^2A \\ 
    \partial_tB=B+(1+ic_1)\partial_z^2B-(1+ic_2)|B|^2B+(d+ic_3)|A|^2B
\end{gather}
where $A$ and $B$ are the coupled fields, $t$ and $z$ are temporal and spatial coordinates, $c_1$ and $c_2$ are the dispersion and nonlinearity parameters, and $d$ and $c_3$ are cross-amplitude and cross-phase modulation coefficients. In the Supplementary Information, we show that coupled Maxwell-Bloch equations, which describe the lasing dynamics of our system from first principles, can be cast into a form similar to the nonlinearly-coupled CCGLE by eliminating the carrier dynamics. Thus, we expect our coupled-laser system to have qualitatively similar states to the CCGLE. We treat the CCGLE as a minimal model that captures the lasing regimes observed in the experiment qualitatively. A better quantitative comparison with the experiment is provided by the first-principles Maxwell–Bloch model (Supplementary Section~\ref{sec:maxwellbloch}), which is more complete but involves many more equations and parameters.

In the Benjamin–Feir instability regime ($c_1 c_2 + 1<0$), the CCGLE supports single-mode and turbulent states, dark solitons, and soliton crystals (Fig. \ref{fig2}a) whose order $N$ also depends on other parameters, most prominently the GVD parameter $c_1$ (Fig. \ref{fig2}b). Single-mode and turbulent regimes are not unique to the CCGLE and also exist in a single Ginzburg-Landau equation. Dark solitons are the coupled-cavity analog of Nozaki-Bekki solitons of the single Ginzburg-Landau equation \cite{nozaki1984exact, opavcak2024nozaki, letsou2025hybridized}: cavity A contains a dark soliton followed by a shockwave, resembling the standard Nozaki-Bekki hole, while cavity B supports a bright pulse which coincides with the dark pulse in cavity A (Fig. \ref{fig2}c). SC solutions, however, do not have an analog in the single Ginzburg-Landau equation and are a distinctive feature of the CCGLE. They consist of several equally spaced bright pulses whose positions alternate in cavities A and B (Fig. \ref{fig2}c). Crystals with different numbers of pulses can be observed; the fifth-order SC is used here as an example.

\begin{figure*}[!htbp]
\centering
\includegraphics[width=0.99\textwidth]{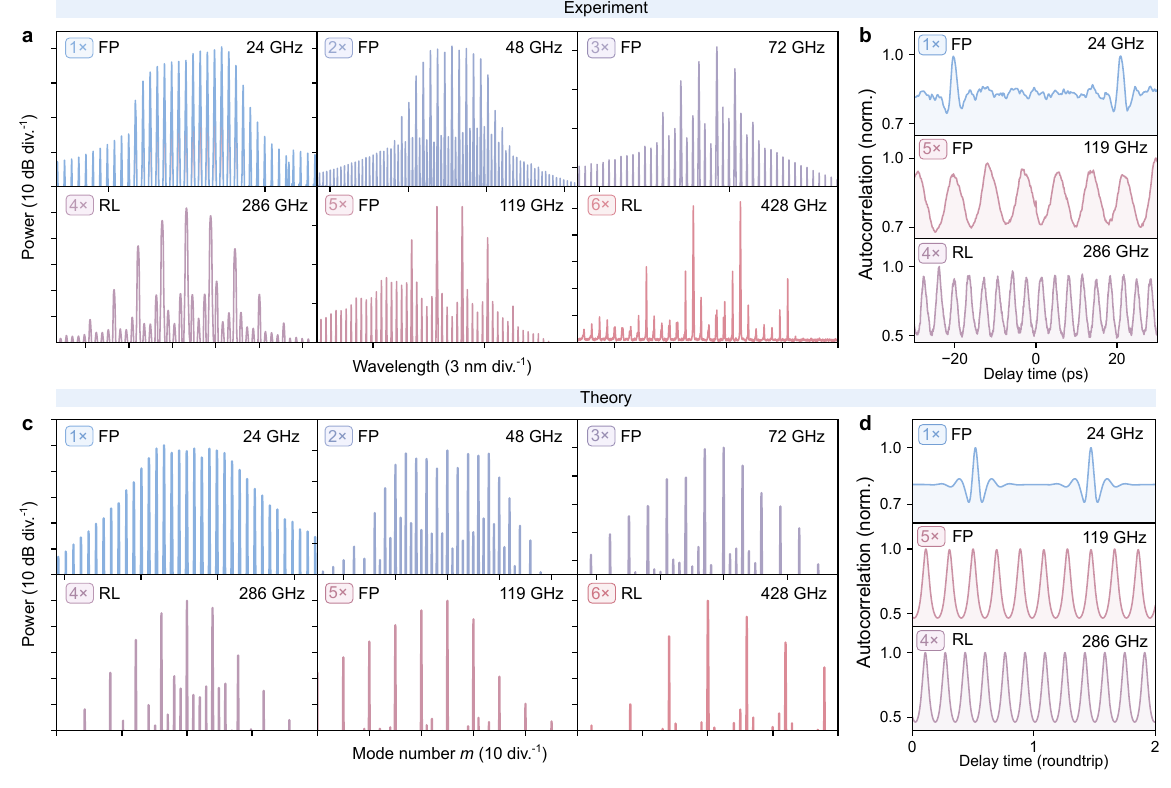}
\caption{\textbf{Soliton crystals in coupled semiconductor lasers}  \textbf{a} and \textbf{c}, Measured and calculated spectra of SC states in coupled FP and RL lasers, from fundamental solitons to sixth-order crystals. The 1x, 2x, 3x and 5x states are obtained from coupled FP, and the 4x and 6x are obtained from coupled RL. Fundamental and second-order spectra feature a flat top, while the higher states are $\mathrm{sech}^2$-shaped. \textbf{b} and \textbf{d}, Measured and calculated autocorrelation traces corresponding to the 1x, 5x and 4x states.}\label{fig4}
\end{figure*}

Maxwell-Bloch simulations \cite{opavcak2019theory, prokoshin2026time} of a system of two coupled lasers produce states similar to both the dark solitons and SCs of the CCGLE (Fig. \ref{fig2}d). These states also appear in the experiment, with autocorrelation traces (Fig. \ref{fig2}e) in good agreement with the theory. The autocorrelation of the dark pulse is a peak flanked by two dips on a constant background, and the RF beatnote (Supplementary Information) further confirms mode-locking. Both the fundamental dark soliton and the fifth-order SC predicted by the CCGLE therefore appear in the Maxwell–Bloch model and in the experiment. Due to the high gain contrast between the cavities in the gain-loss configuration and the strong coupling, the waveform in cavity B mostly follows the waveform of cavity A, and the bright pulse accompanying the dark soliton predicted by the CCGLE cannot be observed in the Maxwell-Bloch model and in the experiment.

\section*{Self-organized SC formation through near-EP parametric gain}
While the coupling-induced anomalous dispersion provides the necessary condition for soliton generation, it does not determine the SC harmonic order $N$, or equivalently, the number of pulses per roundtrip. In our coupled system, this mode selection mechanism is provided by a finite-mode-number parametric instability that develops near the EP. Close to the EP, the laser first enters a single-mode regime. As the operating point is tuned away from the EP, side-mode perturbations (seeded by amplified spontaneous emission) experience a mode-dependent parametric gain, with the largest amplification occurring at a finite mode number $m=N$. The laser thus acts as a self-pumped parametric oscillator \cite{wang2007coherent, mansuripur2016single}, and growth of these modes generates an $N$-periodic modulation around the cavity, which subsequently evolves into an $N$-pulse crystal (Fig. \ref{fig1}f, Fig. \ref{fig3}a). The crystal spacing is therefore set by the position of the parametric-gain maximum, in agreement with the calculated and measured sideband amplification in Fig. \ref{fig1}e.

\begin{figure*}[!htbp]
\centering
\includegraphics[width=0.99\textwidth]{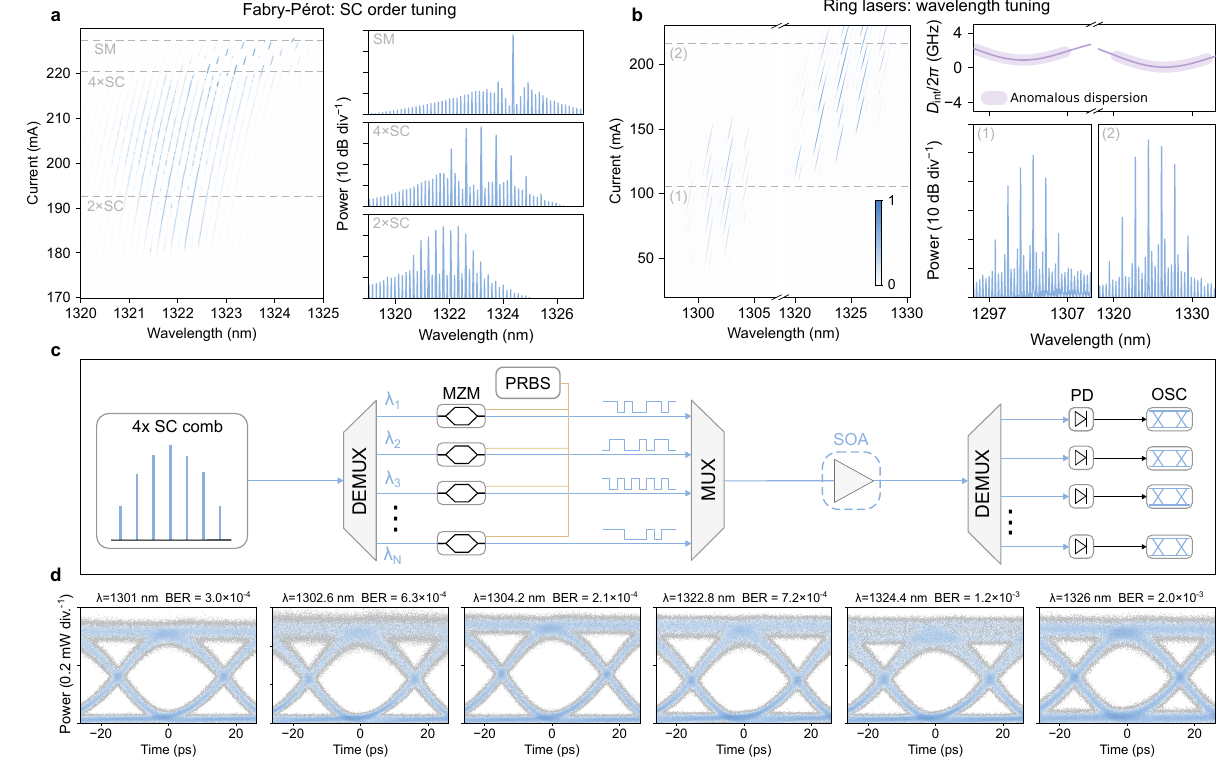}
\caption{\textbf{Reconfigurability of soliton crystals and application to optical communications.} \textbf{a} Spectrogram and individual spectra showing the progression from a second-order to a fourth-order SC and finally to a single-mode regime. \textbf{b}, Spectrogram and individual spectra showing the transition of SC lasing from one to another anomalous dispersion window when increasing the injection current as a result of the red-shift of the gain spectrum, allowing generation of similar fourth-order SCs at different wavelengths, 25 nm away from each other. \textbf{c} Experimental setup used for the data transmission experiment: the frequency comb generated by SC lasing in coupled RL is sent to a wavelength-division multiplexer (WDM), after which each wavelength is modulated by a high-speed Mach-Zehnder modulator (MZM) and amplified by a fibre-coupled semiconductor optical amplifier (SOA). The signals are detected by a photodetector, which is connected to a high-speed sampling oscilloscope to record the eye diagrams. \textbf{d}, Eye diagrams recorded at several wavelengths generated by fourth-order soliton lasing from a coupled RL system. The data rate is 32 Gbit s$^{-1}$. PRBS, pseudorandom binary sequence; PD, photodetector; OSC, oscilloscope; (DE)MUX, (de)multiplexer. }\label{fig5}
\end{figure*}

This differs from the mechanisms compared in Fig. \ref{fig3}a, where $N$ is set by the cavity geometry (colliding-pulse lasers) or by the spectral distance to a fixed feature such as an avoided mode crossing or a control laser (Kerr SCs). In our coupled lasers, $N$ instead follows from the instability spectrum of the near-EP single-mode state.

To distinguish these mechanisms experimentally, we perform an optical injection experiment (Methods), translating the injected longitudinal mode number across the gain spectrum. If the first sideband were selected by a fixed avoided mode crossing, changing the pumped mode would change its spectral distance from that mode crossing, while the preferred absolute sideband position would remain pinned (Fig. \ref{fig3}b). Instead, the measured sideband-gain maximum translates together with the injected mode and remains 5 FSRs away from it (Fig. \ref{fig3}d). The preferred spectral separation is therefore referenced to the lasing mode rather than to a particular cavity mode, as expected for a parametric-gain spectrum.

A further test is provided by grid switching of the fifth-order soliton-crystal state (Fig. \ref{fig3}e). By optically injecting different longitudinal modes belonging to different spectral sub-grids, we generate SCs with the same mode spacing but translated to different absolute mode positions. The persistence of the crystal order under this translation further shows that the state is not pinned to a particular cavity mode or fixed spectral resonance. We therefore refer to these states as self-organized soliton crystals: their periodicity comes from the near-EP instability rather than from the cavity structure or a fixed spectral reference.

\section*{Soliton crystals}
Having established the mechanism that selects the soliton-crystal periodicity, we next characterize the resulting family of harmonic states. We observe states ranging from fundamental solitons to sixth-order SCs (Fig. \ref{fig4}a) and confirm their coherence through autocorrelation measurements (Fig. \ref{fig4}b). These SCs are reproduced numerically by both the Maxwell-Bloch equations (Fig. \ref{fig4}c,d) and the CCGLE (Supplementary Information). As predicted by the CCGLE, the fundamental and second-order states are dark, consistent with their flatter-topped spectra, whereas third- and higher-order SCs consist of alternating bright pulses with $\mathrm{sech}^{2}$-like spectra.

We generate up to sixth-order SCs in coupled RL and up to fifth-order SCs in coupled FP, enabling frequency combs with very high repetition rates without requiring a proportional reduction in the physical cavity length. For example, a 428 GHz comb (which we demonstrate as a sixth-order SC) in a free-running laser would require a 200-$\mu$m-long RL cavity or a 100-$\mu$m-long FP cavity, both of which would significantly degrade performance -- the RL because of the small bend radius, and the FP because of mirror loss, which scales as $1/L$. High-repetition-rate combs can also be obtained in the colliding-pulse configuration, but placing many saturable absorbers in the cavity raises the lasing threshold and reduces output power.

Simulations also predict SCs of higher orders than we observe. The highest repetition rate we measured came from an eighth-order state of a 71 GHz RL device, with two strong lines spaced by 570 GHz (Supplementary Section~\ref{secA1}). Broader combs should be possible by optimizing the device design to achieve wider anomalous dispersion windows, and by carefully balancing the coupling coefficient and pumping strength (Supplementary Section~\ref{sec:maxwellbloch}).

The devices show substantial reconfigurability. In coupled FP devices, the SC order can be switched electrically (Fig. \ref{fig5}a). As the injection current is varied toward the EP, the laser progresses between second-order and fourth-order crystals, an unlocked regime, and single-mode operation. Current tuning simultaneously changes the cavity detuning (the distance from the EP), the gain, and the effective dispersion, thereby modifying the parametric-gain spectrum and the preferred finite-mode instability. In coupled RL, the SC central wavelength can be reconfigured between different anomalous dispersion windows, provided they fall within the gain spectrum of the device (Fig. \ref{fig5}b). We demonstrate 25 nm of central wavelength tunability and show that the resulting frequency combs can serve as multi-wavelength sources for wavelength-division multiplexed optical communications (Fig. \ref{fig5}c,d). Several optical lines from a fourth-order SC at both 1302 and 1324 nm can be used as the optical carrier for optical communications at a data-rate as high as 32 Gbit s$^{-1}$. The measured bit-error rate (BER) for all wavelengths is below the hard-decision forward error correction threshold of $3.8\times 10^{-3}$ \cite{chang2010forward}.

\section*{Discussion and outlook}

We have demonstrated fundamental solitons and higher-order soliton crystals in coupled quantum-dot semiconductor lasers, with repetition rates from 24 to 428 GHz in the main devices and coherent higher-order states extending to 570 GHz. This extends coupled-cavity frequency comb physics into an electrically pumped semiconductor laser platform \cite{tikan2021emergent, komagata2021dissipative, helgason2021dissipative, sanyal2025nonlinear, yelo2026dissipative}. 

The central result is that the inter-cavity coupling supplies both requirements of an SC from laser dynamics alone. Mode hybridization provides the anomalous dispersion that sustains the pulses, and the near-EP parametric-gain instability selects their order N, so the pulse number is set by an instability that the coupling itself creates. Neither a saturable absorber nor a pinned spectral feature is needed. Because both ingredients depend on the operating point rather than on the device structure, the crystal order and the comb wavelength become electrically reconfigurable, in both FP and RL geometries. The combs are already usable, as the 32 Gbit s$^{-1}$ per channel transmission experiment shows.

The comb bandwidth and the highest accessible order are limited mainly by the width of the anomalous-dispersion window and, to a lesser extent, by the gain bandwidth; the 570 GHz state, for example, has only two strong lines. Stronger coupling or near-zero native dispersion would widen the window, and independent control of gain and detuning should give access to broader, higher-order crystals. Improvements in per-line power, RF linewidth and long-term stability will also be important for practical applications.

Looking ahead, the coupled-cavity approach relies only on evanescent coupling and electrical control, so it could be extended to other semiconductor laser platforms, including quantum-well and quantum-cascade lasers. Pulse number selection by the instability of a single-mode state near an EP is a self-organization principle that may extend to other coupled nonlinear oscillators, such as fibre lasers and Kerr combs. The ability to engineer both soliton-supporting dispersion and the instability that selects the crystal periodicity provides a route toward compact, electrically reconfigurable soliton sources for communications, microwave and terahertz photonics, computing and sensing \cite{senica2026continuously}.

\backmatter

\bmhead{Supplementary information}

Details of the device fabrication and additional theoretical analysis of the cavity dispersion and comb generation dynamics are presented in the Supplementary Information.

\bmhead{Acknowledgements}
The authors acknowledge KAUST Core Labs for assistance with device fabrication.

\section*{Declarations}

\begin{itemize}
\item Funding
This work is funded by the King Abdullah University of Science and Technology (KAUST) under Award No. RFS-TRG2024-6196, ORFS-CRG12-2024-6487, RFS-sTRG2026-7454, ORFS-2026-5874.
\item Competing interests
There are no competing interests to declare.
\item Ethics approval and consent to participate
Not applicable
\item Consent for publication
Not applicable
\item Data availability
Experimental data that support the findings of this study will be made available at Zenodo
\item Materials availability
Not applicable
\item Code availability 
Not applicable
\item Author contribution
X.O. designed and fabricated the devices. A.P. performed the experiments with assistance from S.A., M.M. and A.M. A.P. developed the theoretical model and performed numerical simulations with assistance from S.A., M.M. and N.K. A.P. and Y.W. wrote the manuscript. Y.W. supervised the project.
\end{itemize}

\noindent

\clearpage

\bibliography{bibliography}

\clearpage

\begin{appendices}

\section*{Methods}

\subsection*{Device fabrication}
The devices are fabricated in a quantum-dot laser platform. The active region consists of 8 layers of InAs quantum dots in an InGaAs dot-in-a-well (DWELL) structure. The fabrication process is described in detail in the Supplementary Information. The lasers emit in the O-band at around 1310 nm. In this work, we study two batches of devices - coupled FP lasers with an FSR of 24~GHz, and coupled ring lasers with an FSR of 71~GHz. Each batch contains several (15 for FP and 6 for RL) devices with different coupling gaps between the cavities.

\subsection*{Experimental characterization}
In all experiments, the devices are placed on a thermo-electrically cooled stage whose temperature is set to 20~$^{\circ}$C and controlled with a precision of 1~mK. Cavity A is electrically pumped with a precision laser diode driver (Newport ILX Lightwave LDX-3220), while cavity B is reverse-biased with a source meter (Keithley 2602B). Laser light is collected with an anti-reflection (AR)-coated polarization-maintaining (PM) fiber with a spot size diameter of 2.5~$\mu$m (OZ Optics). Optical spectra are recorded using an optical spectrum analyzer (Yokogawa AQ6380), and autocorrelation traces are recorded with an intensity autocorrelator (Femtochrome FR-103XL).

Dispersion profiles are extracted from the transmission spectra of the devices that are measured using a tunable fiber laser operating in the O-band (Keysight N7776C) connected to an optical power meter (Keysight N7742C) using the built-in wavelength sweep function. 

The optical pumping experiment (Fig. \ref{fig1}e and Fig. \ref{fig3}d) is performed using the same O-band fiber laser operating with 6~dBm output power. The central emission wavelength is tuned manually to match a longitudinal mode of the EP laser by applying voltage to the electrical input port of the fiber laser. The optical injection experiment (Fig. \ref{fig3}e) is performed in the same way but with 0~dBm output power. 

The optical data transmission experiment (Fig. \ref{fig5}c,d) uses a tunable optical filter to emulate wavelength division multiplexing. A pseudo-random bit sequence is generated by a bit-error-rate testing module (Keysight M8040A, Keysight M8057B) and applied to an optical intensity modulator (Exail MX1300-LN-40). The signal is amplified by a PM-fiber-coupled SOA (Innolume). The eye diagrams are obtained with a sampling oscilloscope (Keysight N1092C) and the BER is extracted from its built-in software.

\subsection*{Numerical models}

The simulations of Fig. \ref{fig1}e,f and Fig. \ref{fig2}a,b,c are performed with Sakaguchi's nonlinearly-coupled complex Ginzburg-Landau model \cite{sakaguchi1996localized}. All other simulations are performed with a Class-B traveling-wave model described in the Supplementary Information, which is derived directly from Maxwell-Bloch equations \cite{prokoshin2026time}.

\end{appendices}

\clearpage
\onecolumn
\setcounter{secnumdepth}{3}
\setcounter{section}{0}
\setcounter{figure}{0}
\setcounter{table}{0}
\setcounter{equation}{0}
\renewcommand{\thesection}{S\arabic{section}}
\renewcommand{\thefigure}{S\arabic{figure}}
\renewcommand{\thetable}{S\arabic{table}}
\renewcommand{\theequation}{S\arabic{equation}}
\providecommand{\theHsection}{}\renewcommand{\theHsection}{S\arabic{section}}
\providecommand{\theHfigure}{}\renewcommand{\theHfigure}{S\arabic{figure}}
\providecommand{\theHtable}{}\renewcommand{\theHtable}{S\arabic{table}}
\providecommand{\theHequation}{}\renewcommand{\theHequation}{S\arabic{equation}}

\begin{center}
{\LARGE\bfseries Supplementary Information}\\[8pt]
{\large for ``Self-organized soliton crystals in exceptional-point semiconductor lasers''}\\[8pt]
Artem Prokoshin, Saud Alabdulal, Xiangpeng Ou, Mikhail Mishevskii, Nikita Kondratiev, Aram Mkrtchyan, Yating Wan
\end{center}
\bigskip

\section{Mechanisms of harmonic mode-locking}
\begin{figure*}[b]
\centering
\includegraphics[width=0.99\textwidth]{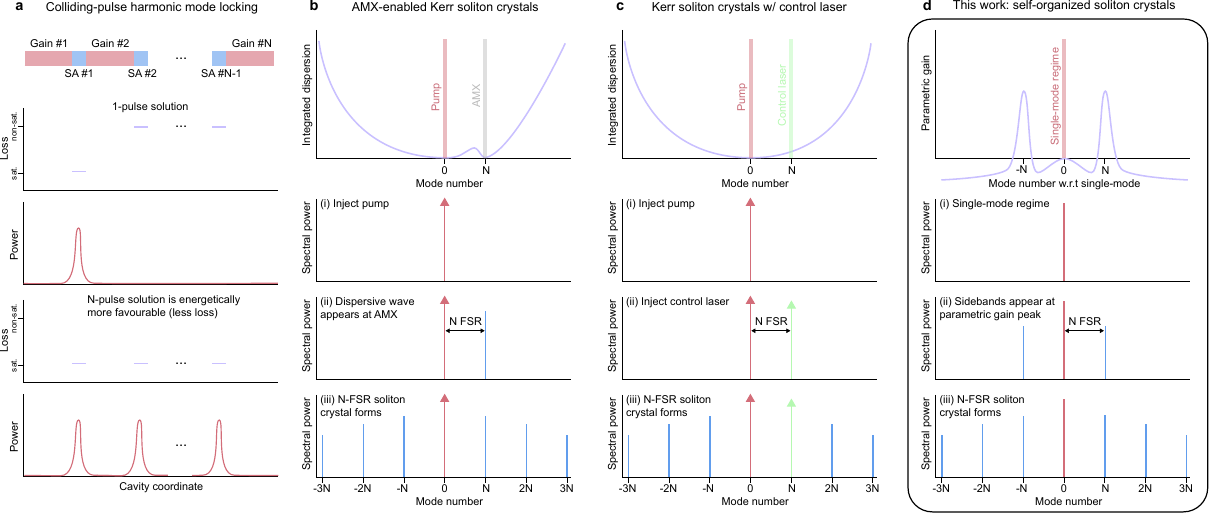}
\caption{\textbf{Different mechanisms of harmonic mode-locking.} \textbf{a}, Harmonic mode-locking in colliding-pulse mode-locked semiconductor lasers. The cavity is divided into $N$ equal parts by $N-1$ saturable absorbers (SA), which forces the laser to operate in a regime with $N$ pulses equidistantly located throughout the cavity. \textbf{b}, Kerr soliton crystals enabled by an avoided mode crossing (AMX). One of the modes close to the AMX experiences enhanced conversion efficiency from the pump laser, which generates a dispersive wave that seeds the $N$th order soliton crystal. \textbf{c}, Kerr soliton crystals with a control laser, similar to the previous case, but the dispersive wave is generated by injecting an external control laser, rather than via an AMX. \textbf{d}, The mechanism used in this work based on the instability of a single-mode solution given by the parametric gain spectrum. Close to the EP, the laser operates in a single-mode regime, but when tuning away from the EP, the side modes experience some gain, which is determined by the parametric gain spectrum derived from the governing equations. The soliton crystal spacing is given by the peak positions of the parametric gain spectrum. }\label{fig_mech}
\end{figure*}

Here we summarize three widely-used mechanisms for the generation of harmonic-mode-locked states, and show that the mechanism demonstrated in this work is distinct from all three. The first mechanism, most common to semiconductor lasers, is harmonic mode-locking in colliding-pulse lasers, shown in Fig. \ref{fig_mech}a: the laser cavity is split into $N$ equal parts by $N-1$ saturable absorbers (SA), which forces the laser to operate at the $N$th harmonic, i.e., with $N$ pulses in the cavity. This can be easily explained from an energetic point of view: having $N$ forward-propagating pulses reduces the loss seen by backward-propagating pulses, thus making this configuration favorable over a configuration with 1 pulse (or any other number of pulses). In this case, the mode-selection mechanism is \textbf{spatial}, that is, the harmonic mode-locking order $N$ is determined by the geometry of the laser cavity. 

The second mechanism, most common in Kerr soliton crystals, is avoided mode crossing (AMX)-enabled soliton crystal generation. In this case, an avoided mode crossing between the fundamental TE mode and the fundamental TM mode exists and modifies the dispersion profile of the fundamental TE mode. This means that one of the longitudinal modes in the vicinity of the mode-crossing (marked ``AMX" in Fig. \ref{fig_mech}b) will be approximately matched with the pump mode, and will experience enhanced light conversion efficiency from the pump mode, thus generating a dispersive wave at this mode, $N$ modes away from the pumped mode. This dispersive wave (whose spatial profile will have $N$ peaks throughout the cavity) serves as the seed for the resulting $N$th order soliton crystal. In this case, the mode-selection mechanism is \textbf{spectral}, that is, the harmonic mode-locking order is determined by the spectral positioning of the AMX relative to the pumped mode. 

The third mechanism, Kerr soliton crystals with a control laser, is similar to the previous one, except here an external control laser is used to create a dispersive wave instead of an AMX. Thus, this mode-selection mechanism is also \textbf{spectral}, as the soliton crystal order is determined by the spectral distance between the pumped mode and the control laser. 

The mode selection mechanism of this work is neither spatial nor pinned to a specific spectral feature. It is not spatial because the laser cavity consists of two cavities of equal length, that is, it is not split into $N$ parts, and it does not exhibit the Vernier effect. The mechanism is not pinned to a spectral feature because there is no control laser and no mode crossing.

\clearpage

\section{Higher-order SCs}\label{secA1}

\begin{figure}[htbp!]
\centering
\includegraphics[width=0.4\columnwidth]{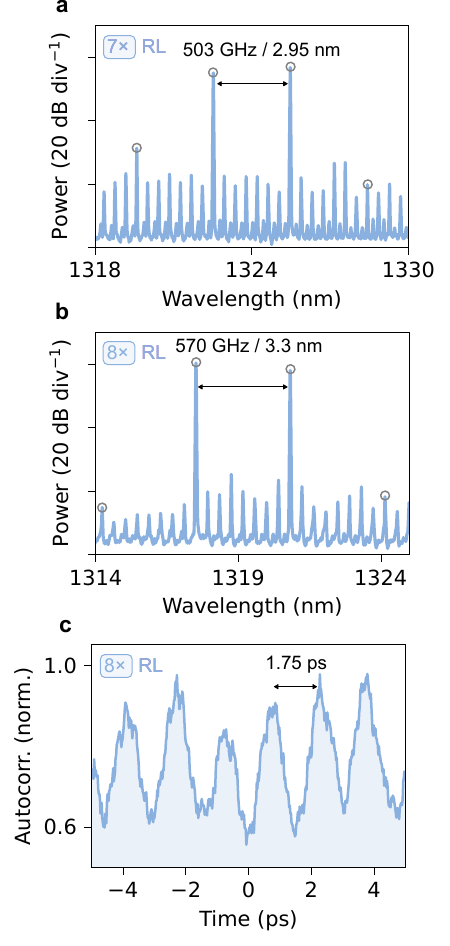}
\caption{\textbf{Higher-order SCs.} \textbf{a}, Optical spectrum of a 7-FSR state, corresponding to a frequency spacing of 503 GHz, or 2.95 nm. \textbf{b} Optical spectrum of an 8-FSR state, corresponding to a frequency spacing of 570 GHz, or 3.3 nm. \textbf{c} Autocorrelation measurement corresponding to the 8-FSR state, with pulse spacing of approximately 1.75 ps. }\label{fige1}
\end{figure}

We also observed spectra with larger mode spacing than those reported in the main text, namely 7-FSR and 8-FSR states in coupled RL, and confirmed their coherence with an autocorrelation measurement (Fig. \ref{fige1}). Since these spectra only have two optical lines with considerable power, we do not report them in the main text. However, they serve as evidence of the possibility of generating higher-order SCs after optimizing the width of the anomalous dispersion window, or alternatively in devices with a smaller FSR. This result is one of the highest repetition rates demonstrated from a single free-running semiconductor laser, indicating the promise of this system for THz generation \cite{SI:arahira1994terahertz, SI:shimizu1997860, SI:osborne2008generation, SI:jiao2011c, SI:kim2011tunable, SI:hurtado2013generation}.

\clearpage

\section{Spectral shape of soliton crystals}\label{secA2}
To further confirm that the observed results are connected to the soliton crystal solutions of the CCGLE, we fit the experimental spectra with the analytical formula for the spectrum of a chirped-sech$^{2}$ pulse, similar to how Kerr solitons are fitted with a sech${^2}$ shape.

Following the notation of Sakaguchi \cite{SI:sakaguchi1996localized}, we consider a soliton defined as follows:
\begin{gather}
    A=W_0 \mathrm{sech}(kx) e^{i\theta(x)} \\ 
    \frac{\partial \theta }{\partial x}=-Q \mathrm{tanh}(kx)
\end{gather}
Where $A$ is the amplitude, $\theta$ is the phase, and $W_0$, $k$ and $Q$ are constants. We integrate the phase equation to obtain:
\begin{equation}
    \theta = -\frac{Q}{k} \mathrm{ln}(\mathrm{cosh}(kx))
\end{equation}

Therefore the amplitude simplifies to:
\begin{equation}
    A=W_0 e^{\mathrm{ln}(\mathrm{cosh}^{-(1+iQ/k)}(kx))}=W_0\mathrm{cosh}^{-(1+iQ/k)}(kx)=\mathrm{cosh}^{-a}(kx)=\mathrm{sech}^a(kx)
\end{equation}
Where we defined $a=(1+iQ/k)$. The Fourier transform is calculated through the Gamma function:
\begin{equation}
    \hat{A}(q)= \int \mathrm{cosh}^a(kx)e^{-iqx}dx=A_0 \Gamma
    \left( \frac{a+iq/k}{2}\right) \Gamma \left( \frac{a-iq/k}{2} \right)
\end{equation}
Where $A_0$ is a constant. After simplifying the Gamma functions, we get for the power spectral density:

\begin{equation}
    |\hat{A}(q)|^2 \propto \frac{1}{Q} \frac{\mathrm{sinh}(\pi Q/k)}{\mathrm{cosh}(\pi Q/k) + \mathrm{cosh}(\pi q/k)} 
\end{equation}

Note that this reduces to the standard $\mathrm{sech}^2$ expression when $Q=0$ since $1+\mathrm{cosh}(\pi q/k)=2\mathrm{cosh}^2(\pi q/2k)$. In the case of strong phase modulation, this expression can produce relatively flat-top spectra, as observed for our 1-FSR and 2-FSR solitons. 

\begin{figure}[htbp!]
\centering
\includegraphics[width=0.4\columnwidth]{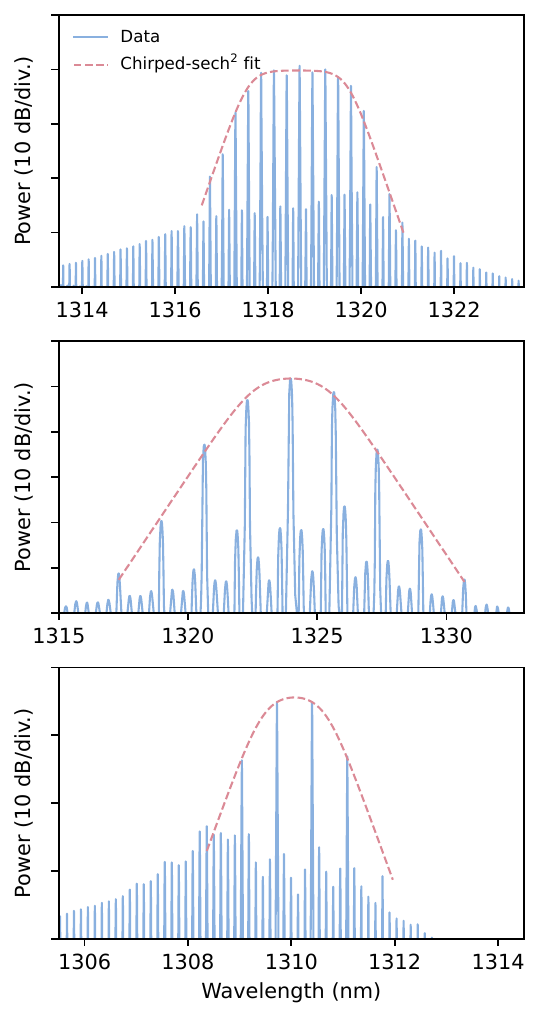}
\caption{\textbf{Spectral shape of SCs.} Three experimental spectra (2x FP, 4x RL, 5x FP) are fitted with the analytical formula for the PSD of a chirped-sech$^{2}$ pulse. Good agreement between the experimental data and the fit further confirm the connection of the observed pulses to soliton crystals of the CCGLE. }\label{fige2}
\end{figure}

The fitted spectra are shown in Fig. \ref{fige2}, showing excellent agreement between the experimental data and the fitting curve, pointing to the connection of our pulses to the soliton crystals of the CCGLE.

\begin{figure}[t]
\centering
\includegraphics[width=0.4\columnwidth]{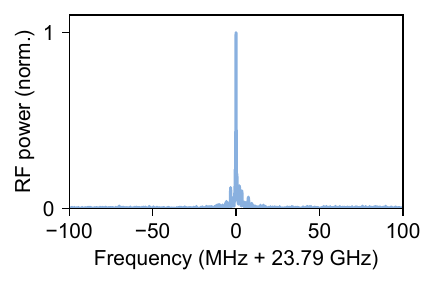}
\caption{\textbf{RF beatnote of the fundamental soliton.} Radiofrequency beatnote obtained from the fundamental soliton of an FP laser, showing the fundamental repetition rate of 23.79 GHz. }\label{fig_rf}
\end{figure}

Also, to further confirm that the observed combs are mode-locked, we present the radiofrequency (RF) beatnote of a fundamental dark soliton in Fig. \ref{fig_rf}.

\clearpage

\section{Nonlinear L-I near EP}\label{secA3}
\begin{figure}[h]
\centering
\includegraphics[width=0.5\columnwidth]{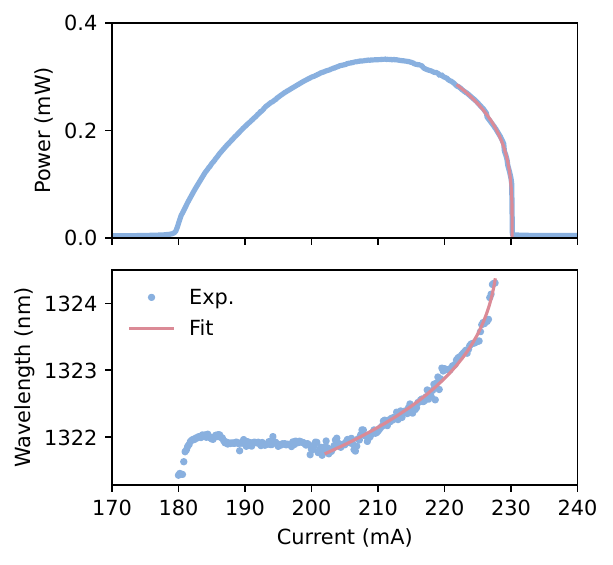}
\caption{\textbf{Nonlinear power and wavelength dependence near EP.} Output power and center-of-mass wavelength of the coupled FP device shown in Fig. 5a of the main text. The curves are fitted with a power-law of the form $(I-I_0)^a$, with $a\approx 0.5$ in both cases. }\label{fige3}
\end{figure}

To confirm that the lasers are operating near an EP, we show the nonlinear dependence of the output power and central wavelength on the injection current, which indicates an EP, as discussed in previous work on EP lasers \cite{SI:liertzer2012pump}. Fig. \ref{fige3} shows the measured dependence of power and center-of-mass wavelength of a coupled FP device, whose spectrogram is also shown in Fig. 5a of the main text. We find a significantly nonlinear dependence of both, and show that both dependencies can be fitted with a power-law of the form $(I-I_0)^a$, with the parameter $a$ equal to approximately $0.5$ for both cases.

\clearpage

\section{Dispersion in the coupled cavities}

\subsection{Dispersion in coupled ring resonators}

Here we derive the coupling-induced dispersion for coupled ring lasers, largely following ref. \cite{SI:yuan2023soliton}. We consider two rings, A and B, with the same length $L$, but distinct effective refractive indices $n_A$ and $n_B$, and therefore different propagation wavevectors $k_A$ and $k_B$. Rings are coupled through a directional coupler (DC) of length $L_{DC}$ with coupling per unit length $\kappa$. We start by writing down the T-matrix of the directional coupler, $T_{DC}$:
\begin{equation}
    T_{DC}=e^{ik_{+}z}\begin{bmatrix}cos(\gamma L_{DC})+i\frac{k_{-}}{\gamma}sin(\gamma L_{DC}) & i\frac{\kappa}{\gamma}sin(\gamma L_{DC})\\
i\frac{\kappa}{\gamma}sin(\gamma L_{DC}) & cos(\gamma L_{DC})-i\frac{k_{-}}{\gamma}sin(\gamma L_{DC})
\end{bmatrix}
\end{equation}
where $k_+=(k_A+k_B)/2$, $k_-=(k_A-k_B)/2$, $\gamma^2=k_-^2+\kappa^2$. Then, we write down the T-matrix for propagation in half of the uncoupled section, $T_{prop}$:
\begin{equation}
    T_{prop}=\begin{bmatrix}e^{ik_{A}(L_{A}-L_{DC})/2} & 0\\
0 & e^{ik_{B}(L_{B}-L_{DC})/2}
\end{bmatrix}
\end{equation}

The total T-matrix of the system $T$ is then calculated as:
\begin{equation}
    T=T_{prop}T_{DC}T_{prop}
\end{equation}

The eigenvalue equation is:
\begin{equation}
    T_{tot}E=e^{i\phi}E
\end{equation}
Where $E=(A, \ B)^T$ is a vector of fields in cavities A and B. The roundtrip phase $\phi$ is equal to:
\begin{equation}
    \phi=k_+L \pm \textrm{arccos}\left[ \textrm{cos}(\gamma L_{DC})\textrm{cos}\left(k_-\Delta L\right) - \frac{k_-}{\gamma} \textrm{sin}(\gamma L_{DC})\textrm{sin}\left(k_-\Delta L\right)\right]
\end{equation}
where $\Delta L=L-L_{DC}$. The resonance condition is $\phi=2\pi m$ with integer $m$, and longitudinal modes of the cavity are defined through this condition. For convenience, we switch from wavenumbers to angular frequencies, also defining the average refractive index $n_+=(n_A+n_B)/2$ and refractive index difference $n_-=(n_A-n_B)/2$:

\begin{equation}
    \phi=\frac{n_+\omega L}{c} \pm \textrm{arccos}\left[ \textrm{cos}(\gamma L_{DC})\textrm{cos}\left(n_- \omega \Delta L/c\right) - \frac{n_-\omega}{\gamma c} \textrm{sin}(\gamma L_{DC})\textrm{sin}\left(n_-\omega \Delta L/c\right)\right]
\end{equation}

Define the uncoupled mode number:
\begin{equation}
    m=\frac{n_+ \omega L}{2\pi c}
\end{equation}

Now we consider coupled mode frequencies $\omega_m^\pm$ which appear when mode number $m$ splits into two modes due to coupling. The phase condition becomes:
\begin{equation}
    \phi=2\pi m=\frac{n_+\omega_m^\pm L}{c} \pm \textrm{arccos}\left[ \textrm{cos}(\gamma L_{DC})\textrm{cos}\left(n_- \omega_m \Delta L/c\right) - \frac{n_-\omega_m}{\gamma c} \textrm{sin}(\gamma L_{DC})\textrm{sin}\left(n_-\omega_m \Delta L/c\right)\right]
\end{equation}

And therefore the resonance frequencies of the two mode families are:
\begin{equation}
    \omega_m^\pm=\omega_m \pm \frac{D_1}{2\pi} \textrm{arccos}\left[ \textrm{cos}(\gamma L_{DC})\textrm{cos}\left(n_- \omega_m \Delta L/c\right) - \frac{n_-\omega_m}{\gamma c} \textrm{sin}(\gamma L_{DC})\textrm{sin}\left(n_-\omega_m \Delta L/c\right)\right]
\end{equation}

Where $D_1$ is the free spectral range (FSR).

\subsection{Dispersion in coupled Fabry-P\'erot resonators}

The T-matrix of a Fabry-P\'erot laser is:
\begin{equation}
    T_{tot} = T_{DC}T_{DC}=T_{DC}^2
\end{equation}
In this case, $L$ and $L_{DC}$ are the same, since the whole cavity is essentially a directional coupler. Diagonalizing the T-matrix gives:
\begin{equation}
    \phi = \frac{n_+\omega L}{c} \pm \gamma L
\end{equation}
Following the same procedure as before, the mode frequencies are:
\begin{equation}
    \omega_m^\pm = \omega_m \pm \frac{D_1L}{2\pi} \sqrt{\kappa^2 + \left(\frac{n_-\omega_m}{c} \right)^2}
\end{equation}

\begin{figure}
    \centering
    \includegraphics[width=0.95\linewidth]{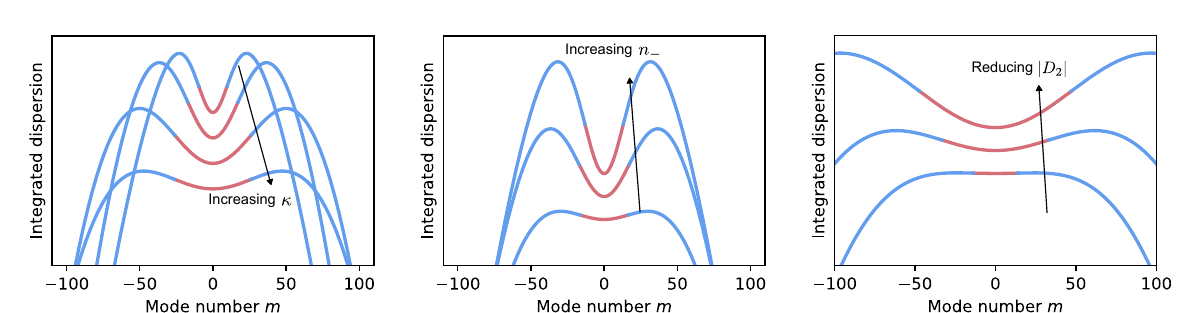}
    \caption{\textbf{Fabry-P\'erot cavity dispersion curves and their dependence on system parameters.} Dispersion profiles for different values of the coupling $\kappa$ (left), refractive index detuning $n_-$ (middle), and native waveguide dispersion $D_2$ (right). The curves are shifted vertically to enhance visibility. The part of the curve where dispersion is anomalous is shown in red.}
    \label{suppdisp}
\end{figure}

Fig. \ref{suppdisp} shows that the width of the anomalous dispersion window can be increased by either increasing the coupling strength $\kappa$ or by reducing the native waveguide dispersion, $D_2$. Thus, even though one can achieve anomalous dispersion by coupling the cavities, it is still beneficial to engineer the native dispersion to be as close to zero as possible.

\clearpage

\section{Maxwell-Bloch equations for coupled-cavity lasers}\label{sec:maxwellbloch}
In this section, we derive a spatiotemporal traveling-wave model of our coupled-laser system based on the Maxwell-Bloch equations. We start with the following equations for the electric field $E$, polarization $P$ and carrier density $N$:

\begin{equation}
    \nabla^2E - \frac{n^2}{c^2} \frac{\partial^2 E}{\partial t^2} = \frac{1}{c^2 \epsilon_0} \frac{\partial^2}{\partial t^2} \left(P + P^* \right)
\end{equation}

\begin{equation}
    \frac{\partial P}{\partial t} = \left(i\omega_0 - \frac{1}{T_2} \right)P + \frac{i\mu}{\hbar} (1+i\alpha_H)^2 EN
\end{equation}

\begin{equation}
    \frac{\partial N}{\partial t} = J - \frac{N}{T_1} +\frac{i\mu}{\hbar} E(P - P^*) + D\frac{\partial^2N}{\partial z^2}
\end{equation}

where $n$ is the refractive index of the medium, $\omega_0$ is the transition frequency, $T_2$ is the polarization dephasing time, $T_1$ is the carrier lifetime, $\mu$ is the dipole moment of the transition, $J$ is the injection current, $\alpha_H$ is the linewidth enhancement factor (LEF), and $D$ is the carrier diffusion coefficient. 

Now, we choose a suitable expansion for $E$, $P$ and $N$. The transverse dependence ($x$ and $y$) of the fields can be described in terms of the transverse mode profiles, which can be obtained by solving the Helmholtz equations. There are two possible choices of basis: the first is the eigenmode basis, in which we consider the symmetric and antisymmetric supermodes of the system. The advantage is that the equations are decoupled from each other, since the overlap integral of the eigenmodes is equal to zero. However, describing the carrier dynamics in this basis is complicated. Thus, we turn to the second choice - describing the fields in terms of the modes of individual waveguides, $\psi_A(x,y)$ and $\psi_B(x,y)$, where $A$ refers to the pumped waveguide (gain cavity), and $B$ refers to the unpumped waveguide (loss cavity). The mode profile $\psi_A$ is calculated by solving the Helmholtz equation in the absence of waveguide $B$, and vice versa. Since these modes are not eigenmodes and therefore are not orthogonal, there will be a linear coupling coefficient between the modes. However, choosing this basis simplifies the description of carrier dynamics. 

Each mode will also be described by its wavevector $k_i$, which is related to its effective index as $k_i=2\pi n_{eff}^i/\lambda_0$, where $\lambda_0$ is the central wavelength. The longitudinal and temporal dependence ($z$ and $t$) of $E$ and $P$ is described in the traveling-wave formalism: the field corresponding to each transverse mode is a superposition of a forward- and a backward-traveling wave, denoted by $+$ and $-$ respectively, namely, $A_\pm$ and $B_\pm$ for the electric field in waveguide $A$ and $B$, and $p_\pm^A$ and $p_\pm^B$ for the corresponding polarization. The carrier density expansion will have three groups of terms: the contributions slowly varying in $z$, $n_0^A$ and $n_0^B$, the carrier gratings due to the interaction of forward- and backward-traveling waves, corresponding to conventional spatial hole burning (SHB) $n_2^A$ and $n_2^B$ and finally, the inter-waveguide carrier grating $n_{AB}$. The general form of the expansions is given below:

\begin{equation}
    \begin{split}
         E(x,y,z,t)=\frac{1}{2}  \psi_A(x,y) \left[ A_+(z,t) e^{i(\omega_0 t - k_Az)} + A_-(z,t)e^{i(\omega_0t+k_Az)} \right] + \mathrm{c.c.} \\ 
         + \frac{1}{2}  \psi_B(x,y) \left[ B_+(z,t) e^{i(\omega_0 t - k_Bz)} + B_-(z,t)e^{i(\omega_0t+k_Bz)} \right] + \mathrm{c.c.} 
    \end{split}
\end{equation}

\begin{equation}
    \begin{split}
        P(x,y,z,t) =  \psi_A(x,y) \left[ p_+^A e^{i(\omega_0 t - k_Az)} + p_-^A e^{i(\omega_0t+k_Az)}  \right] \\
        + \psi_B(x,y) \left[ p_+^B e^{i(\omega_0 t - k_Bz)} + p_-^B e^{i(\omega_0t+k_Bz)}  \right]
    \end{split}
\end{equation}

\begin{equation}
    \begin{split}
        N(x,y,z,t) = |\psi_A(x,y)|^2 n_0^A (z,t) + |\psi_B(x,y)|^2 n_0^B (z,t) \\ 
        + |\psi_A(x,y)|^2 \left[ n_2^A e^{-2ik_Az} + \mathrm{c.c.} \right] + |\psi_B(x,y)|^2 \left[ n_2^B e^{-2ik_Bz} + \mathrm{c.c.} \right] \\ 
        + \left[ \psi_A(x,y) \psi_B^*(x,y) n_{AB}(z,t) e^{-i(k_A-k_B)z} + \mathrm{c.c.} \right]
    \end{split}
\end{equation}

The inter-waveguide carrier grating $n_{AB}$ accounts for inter-waveguide spatial hole burning, that is, the fact that the evanescent field in one waveguide can saturate the gain in the other waveguide. After performing mode projections and eliminating the polarization equations assuming that $T_2$ is faster than any other timescale in the system, we obtain the following ``Class-B" laser equations:

\begin{gather}
    \begin{split}
        \frac{1}{v_A}\frac{\partial A_+}{\partial t} + \frac{\partial A_+}{\partial z} = g_0(1+i\alpha_H) \left( n_0^A[A_+ - \tilde{T_2} \frac{\partial A_+}{\partial t} + \tilde{T_2}^2\frac{\partial^2A_+}{\partial t^2}] + [n_2^A A_- - \tilde{T_2}(n_2^A \frac{\partial A_-}{\partial t} + \frac{\partial n_2^A}{\partial t}A_-)] + \Gamma_{AB} n_{AB} B_+ \right) \\
            - \ell A_+ + i\kappa B_+  + i\Delta_A A_+ + i\frac{k''}{2}\frac{\partial^2 A_+}{\partial t^2} + i\beta(|A_+|^2 + |A_-|^2)A_+  + \eta_{A_+}
    \end{split}\\
    \begin{split}
        \frac{1}{v_A}\frac{\partial A_-}{\partial t} - \frac{\partial A_-}{\partial z} = g_0(1+i\alpha_H) \left( n_0^A[A_- - \tilde{T_2} \frac{\partial A_-}{\partial t} + \tilde{T_2}^2\frac{\partial^2A_-}{\partial t^2}] + [n_2^{A*} A_+ - \tilde{T_2}(n_2^{A*} \frac{\partial A_+}{\partial t} + \frac{\partial n_2^{A*}}{\partial t}A_+)] + \Gamma_{AB}n_{AB}^*B_- \right) \\ 
            - \ell A_-  + i\kappa B_-  + i\Delta_A A_- + i\frac{k''}{2}\frac{\partial^2 A_-}{\partial t^2} + i\beta(|A_+|^2 + |A_-|^2)A_-  + \eta_{A_-}
    \end{split}\\
    \frac{\partial n_0^A}{\partial t} = J_A - \frac{n_0^A}{T_1}(1+\frac{|A_+|^2+|A_-|^2}{I_s}) \\
    \frac{\partial n_2^A}{\partial t} = -\frac{n_2^A}{T_g} - \frac{n_0^A}{T_1}\frac{A_+ A_-^*}{I_s} \\
    \begin{split}
        \frac{1}{v_B}\frac{\partial B_+}{\partial t} + \frac{\partial B_+}{\partial z} = g_0(1+i\alpha_H) \left( n_0^B[B_+ - \tilde{T_2} \frac{\partial B_+}{\partial t} + \tilde{T_2}^2\frac{\partial^2B_+}{\partial t^2}] + [n_2^B B_- - \tilde{T_2}(n_2^B \frac{\partial B_-}{\partial t} + \frac{\partial n_2^B}{\partial t}B_-)] + \Gamma_{AB} n_{AB}^*A_+ \right) \\
        - \ell B_+  + i\kappa A_+   + i\Delta_B B_+ + i\frac{k''}{2}\frac{\partial^2 B_+}{\partial t^2} + i\beta(|B_+|^2 + |B_-|^2)B_+ + \eta_{B_+}
    \end{split}\\
    \begin{split}
        \frac{1}{v_B}\frac{\partial B_-}{\partial t} - \frac{\partial B_-}{\partial z} = g_0(1+i\alpha_H) \left( n_0^B[B_- - \tilde{T_2} \frac{\partial B_-}{\partial t} + \tilde{T_2}^2\frac{\partial^2B_-}{\partial t^2}] + [n_2^{B*} B_+ - \tilde{T_2}(n_2^{B*} \frac{\partial B_+}{\partial t} + \frac{\partial n_2^{B*}}{\partial t}B_+)] + \Gamma_{AB} n_{AB} A_- \right) \\
        - \ell B_- + i\kappa A_-  +  i\Delta_B B_- + i\frac{k''}{2}\frac{\partial^2 B_-}{\partial t^2} + i\beta(|B_+|^2 + |B_-|^2)B_- + \eta_{B_-}
    \end{split}\\
    \frac{\partial n_0^B}{\partial t} = J_B - \frac{n_0^B}{T_1}(1+\frac{|B_+|^2+|B_-|^2}{I_s}) \\
    \frac{\partial n_2^B}{\partial t} = -\frac{n_2^B}{T_g} - \frac{n_0^B}{T_1}\frac{B_+ B_-^*}{I_s} \\ 
    \frac{\partial n_{AB}}{\partial t} = -n_{AB} \left(\frac{1}{T_{AB}} + \frac{\Gamma_{AB}}{I_s T_1} (|A_+|^2 + |A_-|^2 + |B_+|^2 + |B_-|^2) \right) - \frac{n_0^A + n_0^B}{I_s T_1} \left( A_+ B_+^* + A_-^* B_- \right)
\end{gather}

Here, $v_A$ and $v_B$ are the group velocities in cavities A and B, $g_0$ is the linear gain coefficient, $\ell$ is the propagation loss, $\kappa$ is the coupling strength, $\Delta_{A/B}$ is the detuning, $k''$ is the group velocity dispersion (GVD), $n_0^{A/B}$ is the carrier density in cavity A and B respectively, $n_2^{A/B}$ is the respective carrier grating strength, $J_{A/B}$ is the pumping strength, $T_g$ is the SHB grating lifetime, $T_{AB}$ is the intermode grating lifetime, $I_s$ is the saturation intensity, and $\tilde{T_2}=T_2/(1+i\alpha_H)$. We also added an artificial Kerr nonlinearity with coefficient $\beta$, and spontaneous emission noise terms $\eta_{A/B_\pm}$. 

Note that the intermode grating $n_{AB}$ is driven by the product of the $A$ and $B$ fields, meaning that it provides an effectively nonlinear coupling to the field equations. The fields are thus coupled both linearly (through $\kappa$) and nonlinearly (through $n_{AB}$).

This model is used to obtain the theoretical results in Figs. 2d,e and 4c,d of the main text.

\subsection{Sideband gain in traveling-wave simulations}

We begin the numerical study by confirming that the model above can qualitatively reproduce the parametric sideband gain observed in the experiments and from CCGLE simulations. For this, we inject an external optical pump into the forward-traveling wave of cavity A which is represented by an additional term in the boundary condition \cite{SI:prokoshin2026time}:
\begin{gather}
    A_+(z=0, t) = r_1 A_-(z=0,t) + Ee^{i\omega t} \ \ \ \ \ \ \textrm{(Fabry-Pérot)} \\
    A_+(z=0, t) = TA_+(z=L, t) + Ee^{i\omega t} \ \ \ \ \ \ \textrm{(Ring laser)}
\end{gather}

where $E$ is a complex amplitude and $\omega $ is a relative frequency shift, $r_1$ is the facet reflectivity and $T$ is the coupler transmission.

Note that, since this is a Class-B laser model, it cannot produce Rabi splitting of the gain spectrum, which can only be observed in Class-C models describing fast-gain quantum cascade lasers (QCLs) \cite{SI:wang2007coherent, SI:kazakov2017self, SI:silvestri2026effective}. Therefore, observing parametric sideband gain and harmonic frequency combs from this model would prove that the mechanism for their generation is distinct from that of single-cavity QCLs.

\begin{figure}
    \centering
    \includegraphics[width=0.95\linewidth]{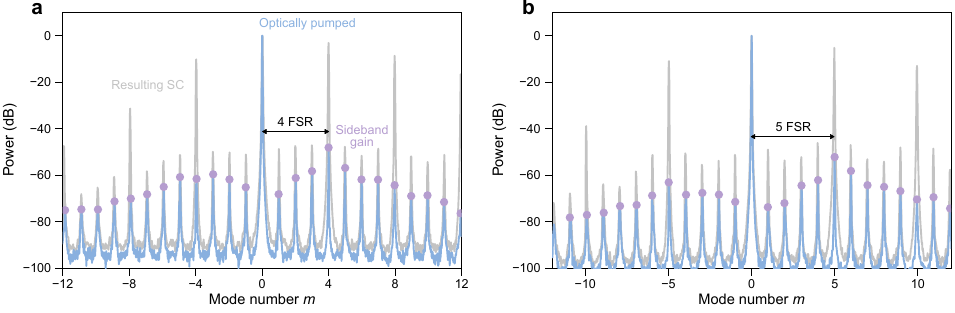}
    \caption{\textbf{Sideband gain in traveling-wave simulations.} \textbf{a}, Optical spectrum obtained in a simulation with optical injection (blue), with sidebands 4 FSRs away from the pumped mode experiencing enhanced amplification compared to the other sidebands. The resulting SC spectrum is shown in gray. \textrm{b}, Same for a 5th order SC. }
    \label{fig:sideband_1}
\end{figure}

\begin{figure}
    \centering
    \includegraphics[width=0.95\linewidth]{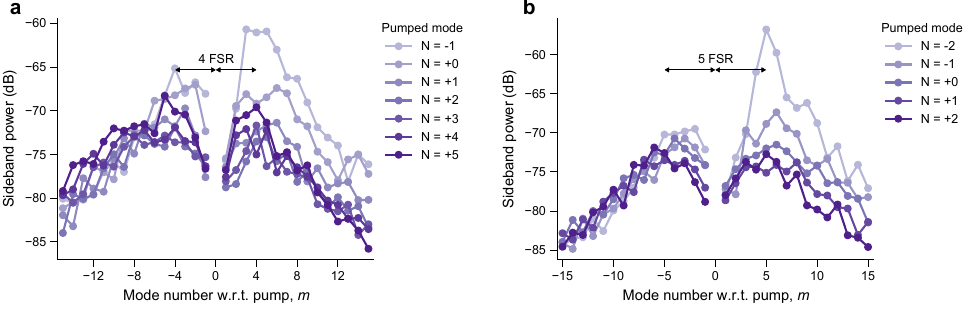}
    \caption{\textbf{Sideband gain spectra for different pump wavelengths.} \textbf{a}, Sideband gain spectra obtained from simulations where a different longitudinal mode (with number $N$) is chosen as the pumped mode. Even though the sideband gain spectra are noisy, their overall shapes remain similar, and a peak at $m=4$ is clearly visible. This indicates that the sideband gain spectrum translates together with the pump. \textbf{b}, Same for a 5th order SC.}
    \label{fig:sideband_2}
\end{figure}

The simulation results in the optical injection configuration are shown in Fig. \ref{fig:sideband_1}, they are very similar to the results of optical injection experiments. The spectra of resulting soliton crystals, shown in gray, indicate that the SC mode spacing is predicted correctly by the sideband gain peak. Next, we translate the pump wavelength across several modes by changing the injection frequency $\omega$, in order to verify that the sideband gain follows the pumped mode. The results are shown in Fig. \ref{fig:sideband_2}: the sideband gain spectra move together with the optically pumped wavelength, and their shapes in relative-mode-number coordinates remain similar, with a characteristic peak at $N=4$ (Fig. \ref{fig:sideband_2}a) and $N=5$ (Fig. \ref{fig:sideband_2}b). This confirms that the sideband gain mechanism is present in traveling-wave equations that are derived from the first-principles Maxwell-Bloch equations, and further reinforces the connection between the experimental results and the simplified CCGLE model.

\begin{figure}[t]
    \centering
    \includegraphics[width=0.95\linewidth]{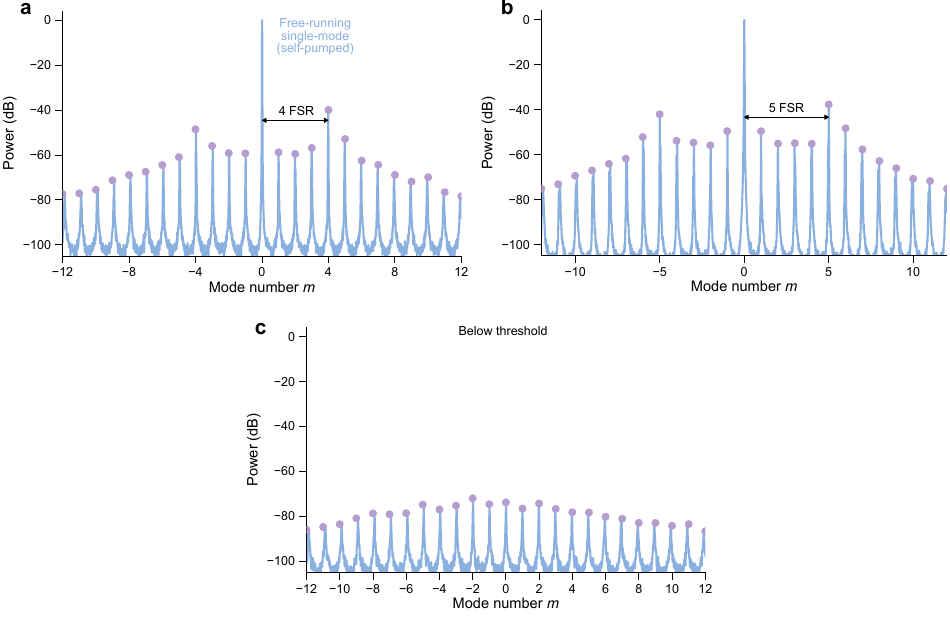}
    \caption{\textbf{Sideband gain in a self-pumped oscillator.} \textbf{a}, Simulated spectrum where the laser operates in the near-EP single-mode regime without optical injection (free-running). The single-mode lasing acts as an optical pump itself and results in the enhanced amplification of the $m=\pm4$ sideband. \textbf{b}, Same for $m=\pm 5$. \textbf{c}, Below-threshold simulation with the same parameters as panel \textbf{a}: there are no sideband gain peaks, and the modal amplitudes simply follow the Lorentzian gain profile.}
    \label{fig:sideband_3}
\end{figure}

Furthermore, it is possible to observe sideband gain even without external optical injection. When the laser operates in the near-EP single-mode regime, it acts as a ``self-pumped oscillator", that is, its own lasing mode itself acts as the optical pump that excites the sidebands, which are seeded by spontaneous emission noise. This is shown in Fig. \ref{fig:sideband_3} for both the 4th and 5th order cases, and these spectra are very similar to those observed experimentally, cf. Fig. 5a of the main text. A below-threshold simulation shows that there are no sideband gain peaks below threshold, and therefore the optical pumping (either external or self-pumping) is necessary to observe the parametric sideband gain.

\subsection{Soliton crystal formation}

\begin{figure}
    \centering
    \includegraphics[width=0.99\linewidth]{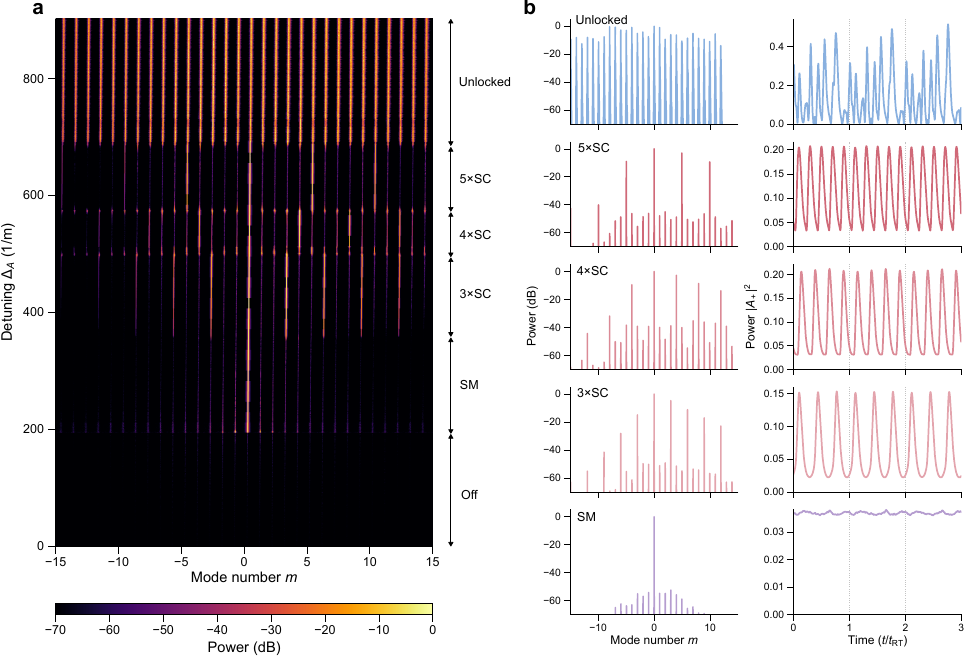}
    \caption{\textbf{Formation of soliton crystals when tuning away from the EP.} \textbf{a}, Waterfall spectrogram obtained in simulations when increasing detuning $\Delta_A$ and performing adiabatic continuation. The laser starts off in the near-EP off regime, goes to anomalous single-mode lasing, then to 3rd, 4th and 5th order soliton crystals, and then operates in the multimode unlocked regime. \textbf{b}, Representative spectra and time traces of each regime.}
    \label{fig:sc_1}
\end{figure}

Here we show an example of how soliton crystals form when tuning away from the EP, and we prove that they indeed exist only near the EP. For this, we keep all parameters fixed and sweep the detuning $\Delta_A$, starting from the near-EP off region. At each detuning point, we run a simulation for 100~ns, and the simulations are adiabatically continued, that is, the field and carrier distributions at the end of one run are used as the initial condition of the next run. The waterfall spectrogram is shown in Fig. \ref{fig:sc_1}. The laser starts in the Off state, after which it turns on at $\Delta_A\approx 200$~m$^{-1}$ and operates in the near-EP anomalous single-mode (SM) regime. When tuning further away, the sideband gain becomes positive and results in the formation of sidebands at $m=\pm3$, resulting in a third-order soliton crystal (3$\times$SC). Then, it switches to a fourth-order and then to a fifth-order SC, before switching to unlocked multimode operation at the fundamental repetition rate. Tuning further away from the EP will not produce any interesting lasing states, the system will remain in the multimode unlocked regime. 

\begin{figure}
    \centering
    \includegraphics[width=0.99\linewidth]{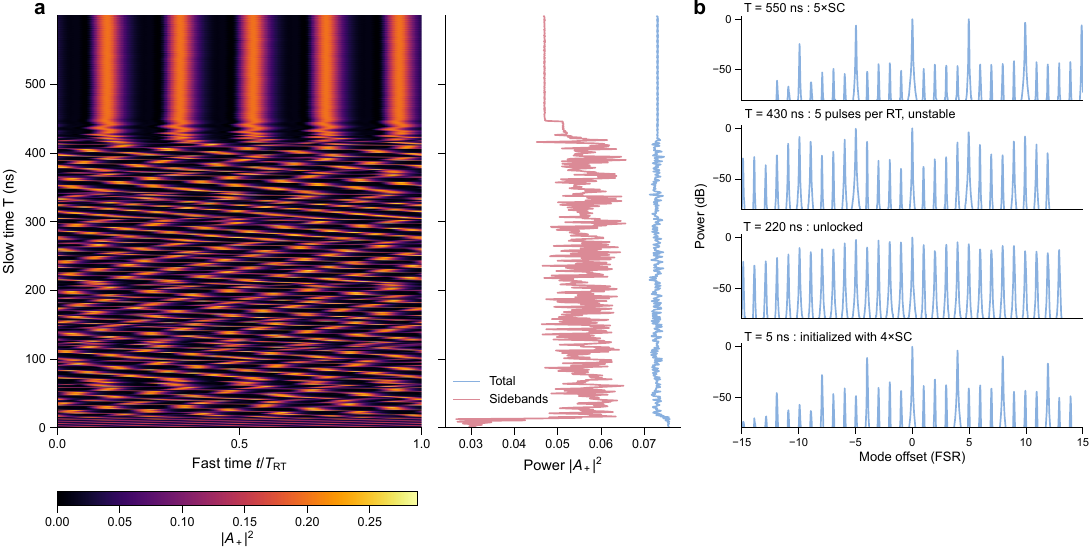}
    \caption{\textbf{Crystallization of a soliton crystal.} \textbf{a}, Waterfall plot of optical power. The system is initialized with a 4th order SC and becomes unlocked after 20~ns. It takes around 450 ns to crystallize into a 5th order SC. \textbf{b}, Representative spectra taken at different times. }
    \label{fig:sc_2}
\end{figure}

Traveling-wave simulations can be complicated, especially in this complex system. They are known to be dependent on initial conditions and noise realizations, and can have several stable solutions depending on the initialization procedure (that is, the system is multistable). In particular, we observe different SC states depending on whether we initialize the simulations with noise, a single-mode state, or by performing adiabatic continuation. Moreover, the soliton crystals can take a very long time to crystallize. For example, in the simulation shown in Fig. \ref{fig:sc_2}, the system is initialized with a fourth-order SC and becomes unlocked after about 20~ns. Then, it takes $\approx$450~ns to crystallize into a fifth-order soliton crystal. These two factors - multistability and long crystallization times - make it difficult to thoroughly explore the phase space of the system with traveling-wave simulations. 

\begin{figure}[htbp]
    \centering
    \includegraphics[width=0.55\linewidth]{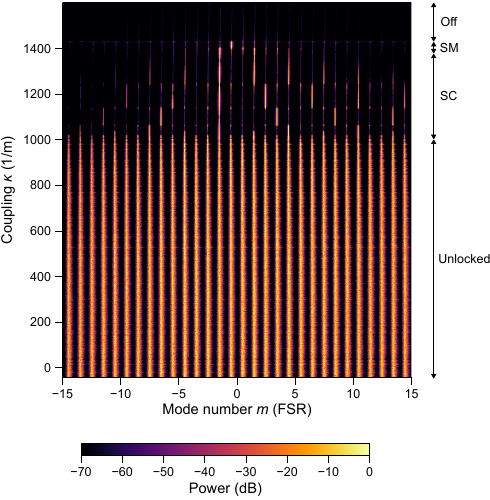}
    \caption{\textbf{Dependence of lasing regimes on coupling strength.} The waterfall spectrogram shows the formation of soliton crystals at sufficiently high coupling strength, whereas the uncoupled laser is multimode unlocked.}
    \label{fig:sc_3}
\end{figure}

We show in Fig. \ref{fig:sc_3} that coupling is necessary to form soliton crystals. Starting from a solitary laser with $\kappa=0$, we sweep the coupling strength up. When the coupling strength becomes sufficiently high, the laser starts to form soliton crystals of different orders, from 3 to 6, before becoming single-mode and turning off at higher values of $\kappa$.

\subsection{Phase diagram}

\begin{figure}[htbp]
    \centering
    \includegraphics[width=0.95\linewidth]{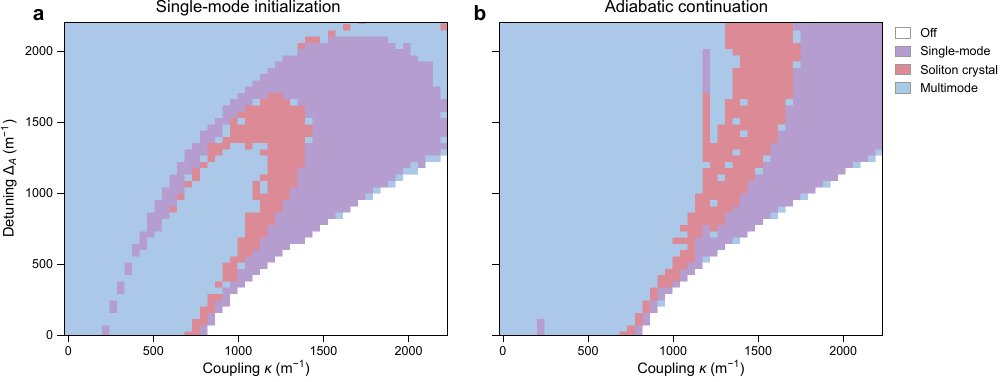}
    \caption{\textbf{Calculated phase diagrams.} \textbf{a}, Phase diagram calculated by initializing the fields with a single-mode regime. \textbf{b}, Phase diagram calculated with the exact same parameters, but adiabatic continuation of the solution is done across detuning sweeps. }
    \label{fig:sc_4}
\end{figure}

To quantify the regions of SC existence, and to further prove the role of coupling and of the proximity to the EP, we calculate phase diagrams of the system in the $\Delta_A-\kappa$ parameter space using the traveling wave model. The phase diagram calculated in Fig. \ref{fig:sc_4}a is obtained by initializing the equations with a single-mode state, and starting each simulation independently. It shows the expected near-EP non-lasing region (white). The background mostly consists of 1-FSR multimode states. There are two main islands corresponding to unconventional near-EP lasing regimes - soliton crystals (red) and single mode (purple). We can see that neither regime exists in an uncoupled device ($\kappa = 0$), and that both regimes disappear when tuning sufficiently far away from the EP (large $\Delta_A$).

The phase diagram in Fig. \ref{fig:sc_4}b is calculated at the same parameters but with a different initialization procedure: at each value of $\kappa$, we start the sweep from $\Delta_A=0$, initializing the system from noise. Then the sweep is continued adiabatically; that is, each consecutive $\Delta_A$ point is initialized with the final result of the previous point. Note that there is some overlap and some difference between the two initialization methods. The overlap regions indicate the regions where the corresponding regime is stable. The region where the methods give different solutions likely indicates metastable states that can be destabilized by minor perturbations.

\subsection{Dependence on dispersion}

\begin{figure}
    \centering
    \includegraphics[width=0.7\linewidth]{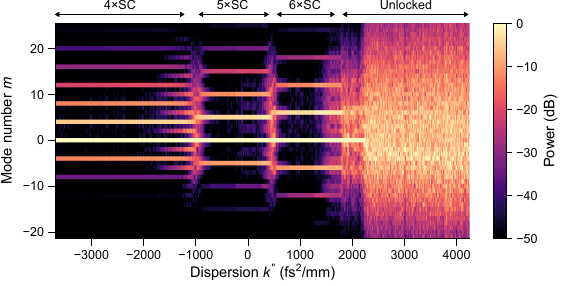}
    \caption{\textbf{Dependence of soliton crystals on group velocity dispersion.} When changing the dispersion from anomalous (negative) to normal (positive), the system can transition between SCs of different orders, and eventually transitions into the unlocked regime.}
    \label{fig:sc_5}
\end{figure}

The resulting SCs depend on the GVD coefficient $k''$: the system can only generate SCs for sufficiently small values of $k''$, otherwise it will operate in the unlocked regime. Additionally, changing the GVD can also change the order of the SCs, as shown in Fig. \ref{fig:sc_5}. Currently, the main limitation of our traveling-wave model is that it assumes a parabolic dispersion profile, although the actual dispersion profile is not parabolic, and also different for ring and FP lasers. Thus, it is important to implement these non-parabolic dispersion profiles in future theoretical work.

\subsection{Towards broader and higher-order SCs}

\begin{figure}
    \centering
    \includegraphics[width=0.95\linewidth]{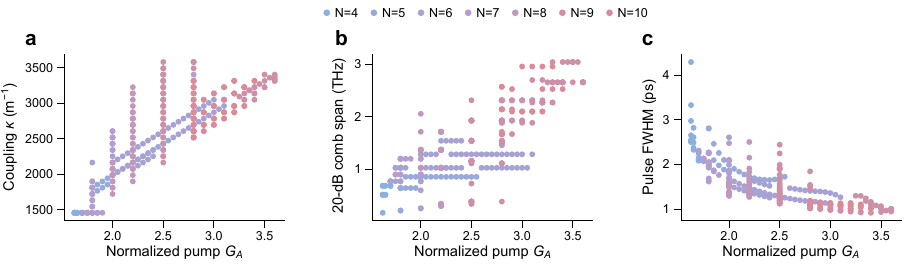}
    \caption{\textbf{Broader and higher-order SCs at higher gain values.} \textbf{a}, Stable SCs found from adiabatically continuing a 4th order SC. \textbf{b}, 20-dB width of the resulting frequency combs. \textbf{c}, Corresponding pulse widths. }
    \label{fig:sc_6}
\end{figure}

Here we show that broader combs, as well as combs with higher repetition rates, can also be achieved in this system. The main tuning knob is the cavity-A gain. We performed adiabatic continuation simulations starting at a narrow 4th order crystal, sweeping up both the cavity-A gain and coupling, since higher coupling is required to sustain SCs if the gain is increased. The resulting stable crystals are shown in Fig. \ref{fig:sc_6}. We observed SCs from 4th to 10th order, with $N$ increasing (on average) with increasing gain. The 20-dB comb width also shows an increasing trend at higher values of gain (Fig. \ref{fig:sc_6}b), and the pulse width decreases (Fig. \ref{fig:sc_6}c). Reaching these soliton crystals in the experiment requires fully separate control of gain and detuning (whereas in our experiment they are controlled together), and a carefully designed coupling strength.

\clearpage

\section{Reduction to CCGLE}
In this section, we will describe how the coupled Maxwell-Bloch equations can be reduced to the nonlinearly-coupled complex Ginzburg-Landau equations (CCGLE), in order to be able to relate our results to the theoretical results of Sakaguchi, who found soliton crystal solutions of the CCGLE \cite{SI:sakaguchi1996localized}.

For simplicity, we consider a unidirectional case, thus we only keep one field in each cavity (we work with two fields, $A$ and $B$), this automatically removes the spatial hole burning contribution. We also eliminate the carrier equations by assuming the gain is sufficiently fast, and assume that $T_{AB}=T_1$:
\begin{gather}
    n_0^A=\frac{J_AT_1}{1+|A|^2/I_s} \\ 
    n_0^B=\frac{J_B T_1}{1+|B|^2/I_s} \\ 
    n_{AB}=-T_1 \frac{ n_0^A  + n_0^B}{I_s}  \frac{AB^*}{1+\Gamma_{AB}I_s^{-1} (|A|^2 + |B|^2)}
\end{gather}

Define $G_{A/B}=g_0 T_1 J_{A/B}$ and normalize the fields so that $I_s=1$. The equations are then:

\begin{gather}
    \begin{split}
        \frac{1}{v} \frac{\partial A}{\partial t} + \frac{\partial A}{\partial z}= \frac{G_A(1+i\alpha_H)}{1+|A|^2} \left( A - \tilde{T_2}\frac{\partial A}{\partial t} + \tilde{T_2}^2 \frac{\partial^2 A}{\partial t^2} \right) \\ - \Gamma_{AB} \left(\frac{G_A(1+i\alpha_H)}{1+|A|^2}+\frac{G_B(1+i\alpha_H)}{1+|B|^2}\right)\frac{|B|^2A}{1+\Gamma_{AB}(|A|^2 + |B|^2)}  + i\frac{k''}{2}\frac{\partial ^2A}{\partial t^2} + i\beta|A|^2A
    \end{split} \\ 
    \begin{split}
        \frac{1}{v} \frac{\partial B}{\partial t} + \frac{\partial B}{\partial z}= \frac{G_B(1+i\alpha_H)}{1+|B|^2} \left( B - \tilde{T_2}\frac{\partial B}{\partial t} + \tilde{T_2}^2 \frac{\partial^2 B}{\partial t^2} \right) \\ - \Gamma_{AB} \left(\frac{G_A(1+i\alpha_H)}{1+|A|^2}+\frac{G_B(1+i\alpha_H)}{1+|B|^2}\right)\frac{|A|^2B}{1+\Gamma_{AB}(|A|^2 + |B|^2)}  + i\frac{k''}{2}\frac{\partial ^2B}{\partial t^2} + i\beta|B|^2B
    \end{split} 
\end{gather}

We Taylor-expand all denominators to first-order only keeping terms up to cubic order in the fields, and also define:
\begin{equation}
    \frac{\partial}{\partial T}=\frac{1}{v}\frac{\partial}{\partial t} + \frac{\partial}{\partial z} \\ 
\end{equation}

which yields:

\begin{gather}
    \begin{split}
        \frac{\partial A}{\partial T}= \left(G_A(1+i\alpha_H)-\ell + i\Delta_A \right) A - (G_A(1+i\alpha_H)-i\beta)|A|^2A + \left(G_A(1+i\alpha_H)\tilde{T_2}^2 + i\frac{k''}{2}\right) \frac{\partial^2A}{\partial t^2}  \\ 
        -(1+i\alpha_H)\Gamma_{AB}(G_A+G_B)|B|^2A
    \end{split} \\ 
    \begin{split}
        \frac{\partial B}{\partial T}= \left(G_B(1+i\alpha_H)-\ell + i\Delta_B \right) B - (G_B(1+i\alpha_H)-i\beta)|B|^2B + \left(G_B(1+i\alpha_H)\tilde{T_2}^2 + i\frac{k''}{2}\right) \frac{\partial^2B}{\partial t^2}  \\ 
        -(1+i\alpha_H)\Gamma_{AB}(G_A+G_B)|A|^2B
    \end{split}
\end{gather}

To simplify the equations, we define the following coefficients:
\begin{gather}
    g_{A/B} = G_{A/B}(1+i\alpha_H)-\ell+i\Delta_{A/B} \\ 
    q_{A/B} = G_{A/B}(1+i\alpha_H)-i\beta \\
    D_{A/B} = G_{A/B}(1+i\alpha_H)\tilde{T_2}^2+ik''/2 \\ 
    c_{AB}=(1+i\alpha_H)\Gamma_{AB}(G_A + G_B)
\end{gather}
This yields the following system of nonlinearly-coupled complex Ginzburg-Landau equations:
\begin{equation}
    \frac{\partial A}{\partial T} = g_AA - q_A|A|^2A - c_{AB}|B|^2A + D_A \frac{\partial^2 A}{\partial t^2} 
\end{equation}
\begin{equation}
    \frac{\partial B}{\partial T} = g_BB - q_B|B|^2B - c_{AB}|A|^2B + D_B \frac{\partial^2 B}{\partial t^2}
\end{equation}

All the coefficients are complex, thus these equations are equivalent to the equations of Sakaguchi \cite{SI:sakaguchi1996localized} up to normalization. This completes the analogy between the laser equations and the CCGLE, thus confirming that the experimentally observed pulses are related to the soliton crystal solutions of the CCGLE.

\begin{figure}
    \centering
    \includegraphics[width=0.5\linewidth]{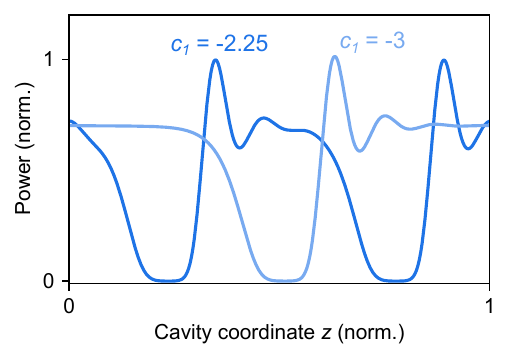}
    \caption{\textbf{Second-order dark solitons.} The system can switch from fundamental to second-order dark solitons by adjusting the dispersion parameter $c_1$. The fundamental and second-order pulses are virtually identical in shape and width.}
    \label{fig:dark}
\end{figure}

\begin{figure}
    \centering
    \includegraphics[width=0.5\linewidth]{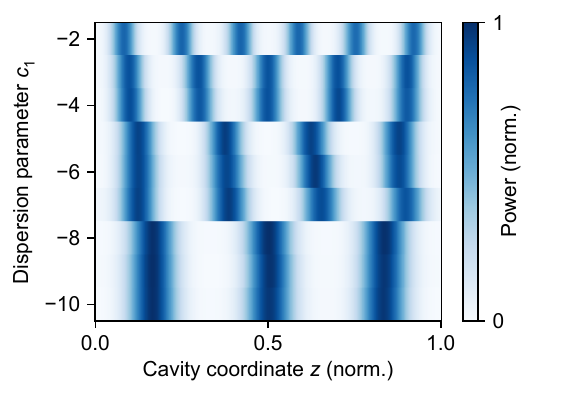}
    \caption{\textbf{SC order dependence on dispersion.} When increasing the absolute value of the dispersion parameter $c_1$ but keeping it negative to remain in the Benjamin-Feir-unstable regime, we observe fewer pulses in the cavity.}
    \label{fig:crystal}
\end{figure}

\subsection{Second-order dark solitons}
Here we show, from CCGLE simulations, that second-order solitons are also dark, featuring two dark pulses in the cavity, which are virtually identical to the 1-FSR pulses shown in Fig. 2 of the main text. Second-order dark solitons are shown in Fig. \ref{fig:dark}. This is also consistent with the flat-top spectral shape of the second-order SCs observed in the experiments (Fig. 4 of the main text).

\subsection{Dependence of SC order on dispersion}
While it is difficult to establish a clear dependence of the order of SCs obtained from Maxwell-Bloch simulations on the parameters, in CCGLE simulations there is a clear dependence of the SC order on the dispersion parameter $c_1$. We keep the dispersion negative to remain in the Benjamin-Feir-unstable regime but increase the magnitude of $c_1$. This results in fewer pulses in the cavity, down to a minimum of three at $c_1=-10$, as shown in Fig. \ref{fig:crystal}. Qualitatively, a ``characteristic pulse width" is determined by the dispersion parameter (also affected by all other parameters), and the SC order depends on how many of these pulses can fit in the cavity, which explains why there are fewer pulses at higher dispersion.

\clearpage

\section{Device fabrication}
The active region consists of 8 layers of InAs QDs, which are buried in an InGaAs dot-in-a-well (DWELL) structure. Detailed information about the epi-structure is summarized in Table \ref{tab:epi-structure}. The fabrication began with the deposition via sputtering and lift-off of the p-contact metal stack (Ti/Pt/Au: 20/50/350 nm) on the as-grown epitaxial wafer. A 300 nm-thick SiO$_2$ layer was deposited via plasma-enhanced chemical vapor deposition (PECVD) to serve as the initial dielectric layer. The first mesa etch was performed using inductively coupled plasma (ICP) etching on an Oxford Cobra 300 system, with an etch depth of 1.6 µm—approximately 200 nm above the QD active region—to define the shallow mesa.
Subsequently, a second layer of SiO$_2$ was deposited to provide additional sidewall protection. The deep mesa etch was then carried out to a depth of ~3.8 µm to reach the n-type GaAs contact layer, ensuring effective current injection. All lithography steps, including p-contact patterning, mesa definition, via formation, and probe metal patterning, were carried out using a Heidelberg DWL66+ laser direct writer.
The n-contact metal stack (Ni/Ge/Au/Ni/Au: 5/20/100/20/200 nm) was deposited using e-beam evaporation, followed by thermal annealing at 380°C in an $N_2$ atmosphere for 30 seconds to form a low-resistance ohmic contact to the n-GaAs. Following this, the devices were passivated with an additional SiO$_2$ layer to protect sidewalls and minimize surface recombination. Contact vias were opened by lithography and etching to expose both p- and n-contact regions. Finally, thick probe pads (Ti/Au: 20/800 nm) were deposited to facilitate wire bonding and probing.
This two-step etch approach, combined with precise alignment and multilayer dielectric protection, enabled robust electrical isolation and high-quality contact formation across the processed laser chips. Afterward, the laser facets were formed by cleaving with no facet coating applied to the surface.

\begin{figure}[htbp]
    \centering
    \includegraphics[width=0.9\linewidth]{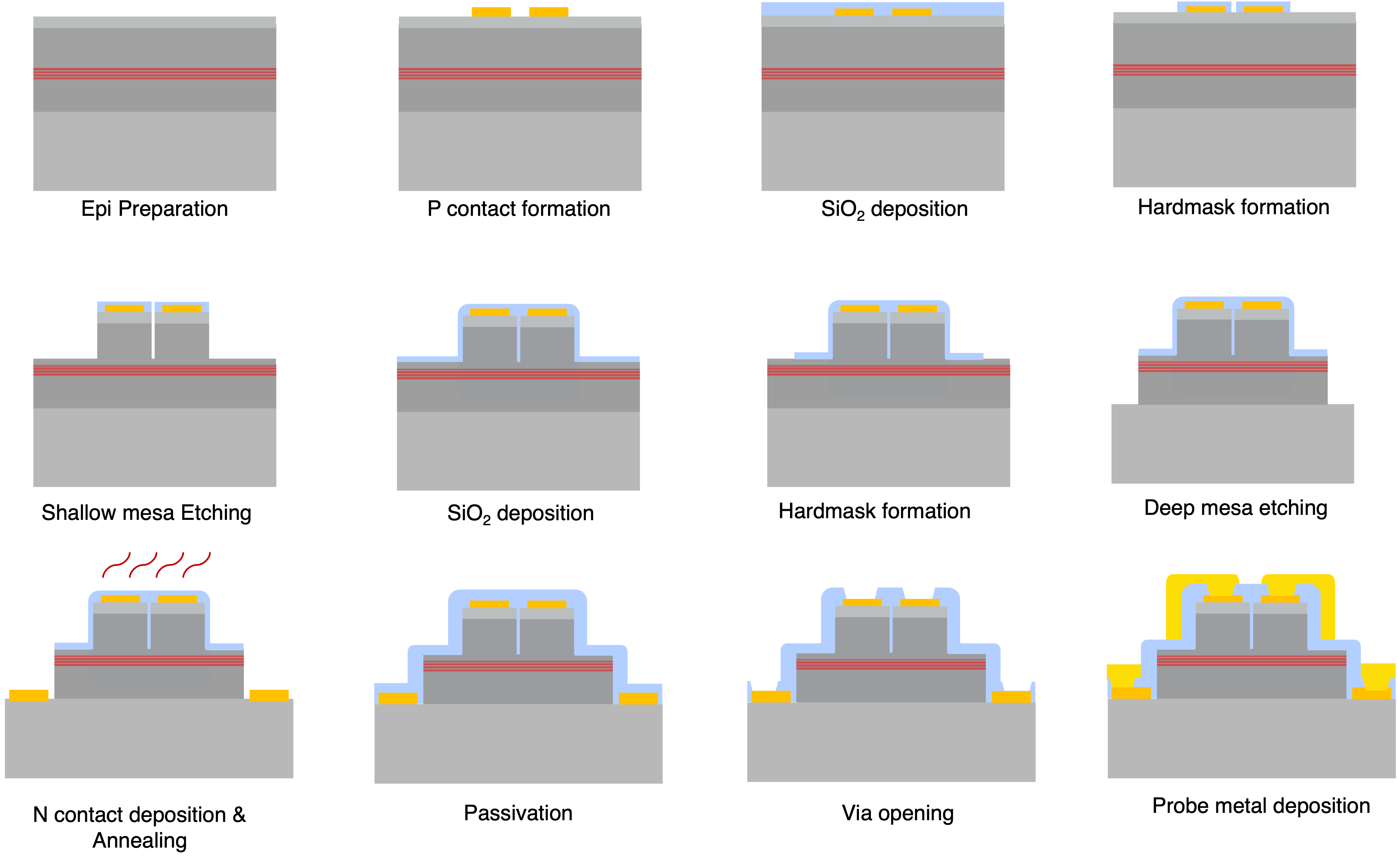}
    \caption{\textbf{Fabrication process of coupled lasers}  Illustration of the fabrication steps, including metal deposition, lithography, and etching procedures.}
    \label{fig:fab}
\end{figure}

\begin{table}[t]
\centering
\renewcommand{\arraystretch}{1.2}
\begin{tabular}{|c|l|c|l|l|}
\hline
\textbf{Layer} & \textbf{Material} & \textbf{Thickness (nm)} & \textbf{Doping (cm$^{-3}$)} & \textbf{Function} \\
\hline
1  & p-GaAs               & 100         & $2\times10^{19}$       & P-contact \\
2  & p-GaAs               & 300         & $1.4\times10^{19}$     & P-contact \\
3  & p-Al$_x$Ga$_{1-x}$As & 20          & $1.4\times10^{19}$     & Grading\\
4  & p-Al$_x$Ga$_{1-x}$As & 1000        & $7\times10^{17}$       & P-cladding \\
5  & p-Al$_x$Ga$_{1-x}$As & 400         & $4.2\times10^{17}$     & P-cladding \\
6  & p-Al$_x$Ga$_{1-x}$As & 20          & $4.2\times10^{17}$     & Grading \\
7  & GaAs                 & 20          & UID                        & Waveguide \\
8  & GaAs barrier (SRL)   & 40 (×8)  & partly p-doped             & Barrier \\
9  & InAs QDs             &             & None                        & Quantum Dots  \\
10 & GaAs         & 60          & UID                        & Waveguide \\
11 & n-Al$_x$Ga$_{1-x}$As & 20          & $6\times10^{17}$       & Grading \\
12 & n-Al$_x$Ga$_{1-x}$As & 1400        & $6\times10^{17}$       & N-cladding \\
13 & n-Al$_x$Ga$_{1-x}$As & 20          & $6\times10^{17}$       & Grading \\
14 & n-GaAs               & 300         & $1\times10^{18}$       & N-contact \\
15 & n-GaAs Substrate     &       & $1\sim1.5\times10^{18}$ & Substrate \\
\hline
\end{tabular}
\caption{\textbf{Epitaxial structure of InAs/GaAs QD laser.} In layers 8 and 9, 40 nm is the total thickness of the barrier layer and the QD layer; the layer is repeated 8 times. UID, unintentionally doped.}
\label{tab:epi-structure}
\end{table}

\clearpage

\clearpage
\begingroup
\renewcommand{\refname}{Supplementary References}

\endgroup

\typeout{get arXiv to do 4 passes: Label(s) may have changed. Rerun}

\end{document}